\documentclass[fleqn,usenatbib]{mnras}

\usepackage{newtxtext,newtxmath}

\usepackage[T1]{fontenc}

\DeclareRobustCommand{\VAN}[3]{#2}
\let\VANthebibliography\thebibliography
\def\thebibliography{\DeclareRobustCommand{\VAN}[3]{##3}\VANthebibliography}

\usepackage{graphicx}	
\usepackage{amsmath}	

\newcommand{\pdv}[2]{\frac{\partial #1}{\partial #2}}

\newcommand{\vgrad}[1]{\mathbf{\nabla}{#1}}

\DeclareMathAlphabet\mathbfcal{OMS}{cmsy}{b}{n}

\renewcommand{\d}{\ensuremath{\partial}}

\newcommand{\ex}{\ensuremath{\mathbf{e}_{x}}}

\newcommand{\ez}{\ensuremath{\mathbf{e}_{z}}}
\newcommand{\iii}{\text{i}}
\newcommand{\KK}{\ensuremath{\mathbf{K}}}
\newcommand{\x}{\ensuremath{\mathbf{x}}}
\newcommand{\kk}{\ensuremath{\mathbf{k}}}

\usepackage{lipsum}

\newcommand{\hatin}[1]{_{\hat{#1}}}

\usepackage{lipsum}

\newcommand{\vEMF}{\boldsymbol{{\mathcal{E}}}}
\newcommand{\mean}[1]{\left\langle #1 \right\rangle}

\newcommand{\vmean}[1]{\left\langle \mathbf{#1} \right\rangle}

\title[]{Globally Coherent Dynamo Waves in Thin Accretion Disks}

\author[Jonatan Jacquemin-Ide et al.]{
Jonatan Jacquemin-Ide,$^{1}$\thanks{E-mail: Jonatan.Jacquemin@colorado.edu}
Henrik Latter,$^{2}$
Mitchell C. Begelman,$^{1,3}$
Jason Dexter,$^{1,3}$
\\
$^{1}$JILA, University of Colorado and National Institute of Standards and Technology, 440 UCB, Boulder, CO 80309-0440, USA\\
$^{2}$Department of Applied Mathematics and Theoretical Physics, University of Cambridge, Wilberforce Road, Cambridge CB3 0WA, UK\\
$^{3}$Department of Astrophysical and Planetary Sciences, University of Colorado, 391 UCB, Boulder, CO 80309-0391, USA
}

\date{Accepted XXX. Received YYY; in original form ZZZ}

\pubyear{\the\year{}}

\begin{document}
\label{firstpage}
\pagerange{\pageref{firstpage}--\pageref{lastpage}}
\maketitle

\begin{abstract}
We investigate the spatial and temporal coherence of
the magnetorotational instability (MRI) dynamo and its
role in powering and regulating the variability of
accretion disk coronae. Using three high-resolution
global general relativistic magnetohydrodynamic
simulations with disk thicknesses $h/r=0.1$, $0.2$,
and $\sim0.3$, we find that the coherence of the
dynamo cycles decreases with increasing disk thickness.
In our thinnest disk, the magnetic structures
traditionally associated with butterfly diagrams are
part of a more complex wave pattern propagating both
radially outward and vertically away from the disk
midplane. We measure mean-field dynamo coefficients
and find that a simple mean-field closure is applicable
only in our thinnest disk. Using these coefficients, we develop a kinematic theory
for the propagation of dynamo waves in global accretion
disks, finding excellent agreement with their
characteristic frequencies, radial extent, wavefront
trajectories, and magnetic polarization.
In particular, the theory reproduces the amplitude
ratio between the radial and toroidal magnetic fields
to within $\sim20\%$ at $R\lesssim35\,r_g$, and their
phase difference of $3\pi/4$ over nearly the entire
radial extent explored. The theory also provides
a possible explanation for the reduced coherence of
the dynamo cycles in thicker, more strongly magnetized
disks. We find that dynamo waves transport magnetic
energy into the disk atmosphere and organize regions
of enhanced current density. After spatial integration, the associated Poynting
flux exhibits rms fluctuations of $\sim32$--$35\%$
of its temporal mean and retains spectral signatures
of individual dynamo waves. Furthermore, the waves
are accompanied by atmospheric pressure and density
fluctuations that can be understood in terms of
vertical force balance. Our results suggest that
MRI dynamo waves provide a physical mechanism for
generating coronal variability independently of
fluctuations in the mass accretion rate.
\end{abstract}




\section{Introduction}
One of the challenges in the study of black hole (BH) accretion is to connect the variability of the observed emission to the physical processes governing accretion and energy dissipation. In X-ray binaries (XRBs),
the X-ray emission exhibits variability over a broad range of
timescales, including both stochastic broadband variability
and quasi-periodic oscillations (QPOs;
\citealt{remillard_x-ray_2006,done_modelling_2007,
ingram_review_2019}). Much of the rapid X-ray variability is associated with
the hard component of the X-ray spectrum, whereas the
thermal emission from the optically thick accretion disk
is comparatively stable in disk-dominated states.
The hard X-ray emission is generally attributed to the
Comptonization of soft photons by a hot plasma of largely
unknown geometry, commonly referred to as the corona.
Similar X-ray variability properties are observed in
active galactic nuclei (AGN) on considerably longer
timescales, suggesting a common physical origin across
BH masses \citep{uttley_non-linear_2005,uttley_x-ray_2014}.
In AGN, however, the relationship between
X-ray and optical/UV variability is more complex
than expected from the reprocessing of coronal
irradiation by the disk alone, suggesting that
part of the variability originates intrinsically
within the disk
\citep{neustadt_using_2022,hagen_what_2024}.
Thus, understanding the observed variability of
accreting BHs requires understanding both the physical
nature of the corona and its coupling to the underlying
accretion disk.

Despite its observational prominence, what determines the
formation, geometry, energetics, and variability of the
corona remains largely unknown. In XRBs, the relative contribution of the
corona to the total emission varies dramatically throughout
an outburst. In particular, the suppression of the Comptonized
component during the transition to the soft state is generally
accompanied by a substantial reduction in the amplitude of
the X-ray variability
\citep{remillard_x-ray_2006,done_modelling_2007}.
In some tidal disruption events (TDEs), a hard Comptonized component emerges hundreds of days after the optical peak, following an initially thermal X-ray spectrum \citep{yao_tidal_2022,guolo_systematic_2024}, suggesting that disk formation does not necessarily coincide with the formation of a radiatively important corona. 
Observational constraints on the geometry of the
corona have recently improved through X-ray
polarization measurements with the Imaging X-ray
Polarimetry Explorer (IXPE), which favor a corona
extended along the plane of the accretion disk in
both Cygnus X-1 and NGC 4151
\citep{krawczynski_polarized_2022,gianolli_uncovering_2023}.
Although these measurements do not uniquely constrain the coronal geometry
\citep{poutanen_polarized_2023,dexter_relativistic_2024},
they motivate the study of sandwich-like coronae,
in which the accretion disk is surrounded on both
sides by a hot corona extending over a broad range
of radii.

Powering the corona requires transporting a fraction
of the accretion power into the low-density disk
atmosphere. Magnetic fields provide a natural means
of transporting this energy
\citep{galeev_structured_1979,haardt_two-phase_1991},
which can subsequently be dissipated through magnetic
reconnection to heat the plasma and accelerate particles.
The energetics of such magnetized coronae have been
explored using statistical models of magnetic loops
anchored in the turbulent disk
\citep{uzdensky_statistical_2008},
while \citet{goodman_reconnection_2008} argued that
accretion disk coronae may naturally evolve toward
conditions favorable to fast magnetic reconnection.
More recently, analytical models and particle-in-cell
(PIC) simulations of radiative magnetic reconnection
have shown that reconnection-powered Comptonization
can reproduce hard-state X-ray spectra and generate
non-thermal high-energy tails
\citep{beloborodov_radiative_2017,
sridhar_comptonization_2021,sridhar_comptonization_2023}.
These latter studies, however, generally assume a
pre-existing magnetized corona and do not address
the large-scale processes through which magnetic
energy is supplied to it.
\citet{blackman_coronae_2009} argued that efficient
magnetic energy transport requires magnetic structures
large enough to rise buoyantly into the corona before
being destroyed by turbulence.

The magnetorotational instability
\citep[MRI;][]{balbus_powerful_1991,balbus_instability_1998}
not only drives turbulence in accretion disks but also sustains a dynamo capable of generating large-scale magnetic fields
\citep{brandenburg_dynamo-generated_1995,hawley_local_1996}.
The generation of these fields is accompanied by the vertical transport of magnetic energy
\citep{miller_formation_2000,blackman_coronae_2009,
blaes_dissipation_2011,begelman_accretion_2015},
a fraction of which can be dissipated in the low-density disk atmosphere, naturally producing a hot corona
\citep{schnittman_x-ray_2013,jiang_radiation_2014,
jiang_global_2019}.
Interestingly, the efficiency with which the accretion
disk powers its corona appears to depend strongly on
its magnetic field configuration. Using stratified, two-temperature shearing box simulations, \citet{bambic_local_2024-1,bambic_local_2024}
showed that introducing a moderate net vertical magnetic flux increases the fraction of the cooling power released at $|z|>2H$ to $\gtrsim 30\%$, considerably above that found in zero-net-flux simulations. Enhanced dissipation in low-density regions has also
been found in global GRMHD simulations of thin
magnetically arrested disks \citep{scepi_magnetic_2024}.
Understanding coronal energetics therefore requires understanding how the magnetic field configuration of the disk emerges from the interplay between MRI dynamo action and large-scale magnetic flux transport.

In addition to generating large-scale magnetic fields,
the MRI dynamo introduces variability on timescales
longer than those characteristic of the turbulence.
In vertically stratified shearing boxes, the mean
toroidal field undergoes quasi-periodic polarity
reversals on timescales of order ten orbital periods,
with regions of alternating polarity propagating away
from the disk and giving rise to the so-called
butterfly diagrams
\citep{brandenburg_dynamo-generated_1995,davis_sustained_2010,
gressel_characterizing_2015,salvesen_accretion_2016}.
The coherence of these cycles appears to depend
strongly on the properties of the accretion flow,
including its geometrical thickness and magnetization
\citep{salvesen_accretion_2016,hogg_testing_2016,hogg_influence_2018,
jacquemin-ide_thinner_2026}.
If these magnetic structures contribute significantly
to the energy supplied to the corona, dynamo cycles
may provide a mechanism for generating low-frequency
X-ray variability independently of fluctuations in
the mass accretion rate
\citep{oneill_low-frequency_2011,hogg_testing_2016,
hogg_influence_2018}.

Whether dynamo cycles produce observable variability
depends crucially on their radial coherence:
fluctuations generated independently at different
radii may average out in the spatially integrated
emission, whereas dynamo waves coherent over a
sufficiently broad range of radii may drive correlated
fluctuations in the coronal power.
Previous global simulations of MRI turbulence have
identified such radially coherent magnetic structures
and explored their potential connection to the
variability of accreting BHs
\citep{oneill_low-frequency_2011,hogg_testing_2016,
hogg_influence_2018}.
Despite extensive studies of the vertical propagation
of dynamo waves, the physical origin of their radial
coherence, their propagation through the accretion
flow, and their role in coronal energetics remain
poorly understood.

In our companion paper \citep{jacquemin-ide_thinner_2026},
we investigated the generation and transport of
large-scale magnetic fields in accretion disks with
different geometrical thicknesses, finding that MRI
dynamo action leads to the formation of magnetically
elevated disk atmospheres, providing a natural
environment for the formation of a corona.
Here, we use the same suite of high-resolution,
global general-relativistic magnetohydrodynamic (GRMHD)
simulations, described in Section~\ref{sec:num_meth},
to investigate the spatial and temporal coherence
of the MRI dynamo and its role in powering the disk
atmosphere.
In Section~\ref{sec:wave_prop}, we show that
the magnetic structures traditionally associated with
butterfly diagrams are part of a more complex wave
pattern, propagating both radially and vertically
through the accretion flow.
We measure the mean-field coefficients of the MRI
dynamo in Section~\ref{sec:meanfield_all} and develop
a theory for the propagation of dynamo waves in
Section~\ref{sec:wave_theory}, which we validate
against our simulations in Section~\ref{sec:validation}.
Finally, in Section~\ref{sec:consequences}, we investigate
the contribution of these waves to the vertical
transport of magnetic energy and their connection
to fluctuations in the thermodynamic properties
of the disk atmosphere.

\section{Numerical Methods}
\label{sec:num_meth}
\subsection{Numerical methods}

This work builds on the suite of GRMHD simulations introduced in our companion paper \citep{jacquemin-ide_thinner_2026}, where we investigated the dependence of magnetic-field generation and transport on disk thickness. Here, we briefly recall the numerical ingredients and initial configurations relevant to the present analysis.

The numerical evolution is performed with the GPU-accelerated code \texttt{H-AMR} \citep{Liska2022}. The code integrates the equations of ideal GRMHD using an HLL Riemann solver, piecewise parabolic reconstruction \citep{Colella}, and a second-order temporal integration scheme. The computational mesh is expressed in spherical-polar Kerr-Schild coordinates $(r,\theta,\varphi)$ \citep{gammie_harm_2003}, although we also make use of the cylindrical coordinates $(R,z)$ in our analysis. Lengths and times are expressed in units of $r_{\rm g}=GM/c^2$ and $r_{\rm g}/c$, respectively, and we set $G=M=c=1$ in the numerical calculations. We absorb the factor of $4\pi$ into the definition of the magnetic field, such that the magnetic pressure is $p_{\rm mag}=b^2/2$, with $b$ denoting the magnitude of the fluid-frame magnetic-field four-vector.

The three simulations differ primarily in their thermal disk thickness, covering $h/r\sim0.1$--$0.3$, but share an initially purely toroidal magnetic field with plasma $\beta_{\rm ini}=5$. Different approaches are used to establish and maintain the desired disk thicknesses: the thickest disk evolves adiabatically from an equilibrium torus, whereas the thicknesses of the two thinner disks are controlled through an explicit cooling prescription \citep{noble_direct_2009}.

For the $h/r\sim0.3$ model, we use the simulation of \citet{liska_large-scale_2020}, also studied in detail by \citet{jacquemin-ide_magnetorotational_2024}. The central black hole has a dimensionless spin $a=0.9$, and the thermodynamics of the fluid are governed by an ideal-gas equation of state with $\gamma=5/3$. Initially, the torus has a pressure maximum at $r_{\rm max}=13.792\,r_g$ and extends from $r_{\rm in}=6\,r_g$ to $r_{\rm out}\approx4\times10^4\,r_g$. Its thermal thickness increases from $h/r\sim0.2$ near the initial pressure maximum to $h/r\sim0.3$ during the simulation. Over most of the disk, the effective grid contains $1872\times624\times1024$ cells, yielding approximately 70--90 cells per thermal scale height.

The $h/r=0.1$ and $0.2$ models are constructed directly from prescribed density distributions, with $\rho\propto r^{-1}$ in the radial direction and a Gaussian profile in latitude. In both cases, the initial disk extends over $6.5\,r_g\leq r\leq3000\,r_g$, the outer radial boundary of the computational domain is located at $10^4\,r_g$, and the black hole spin is $a=0.9375$. Cooling following \citet{noble_direct_2009} prevents the disks from heating beyond their prescribed thermal thicknesses.

We use the same mesh configuration for both thinner disks. Starting from a resolution of $1344\times576\times1024$\footnote{The quoted base resolution applies to the equatorial region. Away from the midplane, external derefinement reduces the number of azimuthal cells toward the poles, alleviating the CFL constraint \citep{Liska2022}.}, we successively refine the grid within $|z|/R=0.268$ and $|z|/R=0.132$. The resulting effective resolution in the equatorial region is $5376\times2304\times4096$, corresponding to 64 and 128 cells per thermal scale height for $h/r=0.1$ and $0.2$, respectively. The numerical resolution of the MRI is examined in our companion paper \citep{jacquemin-ide_thinner_2026}, using both conventional quality factors \citep{hawley_assessing_2011,hawley_testing_2013} and the mean-field quality factors introduced by \citet{jannaud_numerical_2026}. Overall, the simulations largely satisfy both sets of criteria.
\subsection{Analysis methods}

Our analysis distinguishes between the axisymmetric flow and its non-axisymmetric fluctuations through a Reynolds decomposition,
\begin{equation}
X=\mean{X}+\delta X,
\label{Eq:Rey_avg}
\end{equation}
where the mean is defined as an azimuthal average,
\begin{equation}
\mean{X}=\frac{1}{2\pi}\int_0^{2\pi}X\,\rm{d}\varphi.
\end{equation}
Throughout this work, we use the terms mean and axisymmetric interchangeably. Although $\mean{\delta X}=0$ by definition, correlations between fluctuating quantities, such as $\mean{\delta X\delta Y}$, need not vanish and characterize the nonlinear contribution of turbulence to the evolution of the mean quantities.

When examining the radial dependence of disk properties, we also average the axisymmetric quantities over a finite latitudinal interval around the midplane. We denote this disk average by
\begin{equation}
X_{|{d}}=
\frac{\int_{\theta_1}^{\theta_2}\sqrt{-g}\,\mean{X}\,\rm{d}\theta}
{\int_{\theta_1}^{\theta_2}\sqrt{-g}\,\rm{d}\theta},
\label{Eq:disk_avg}
\end{equation}
with integration boundaries given by
\begin{equation}
\theta_{1,2}=\frac{\pi}{2}\pm\arctan\left(N_h\frac{h}{R}\right).
\end{equation}
The value of $N_h$ is selected for each simulation to capture the turbulent disk region without including the jet funnel. This latitudinal averaging is always performed on the azimuthally averaged quantities.

Finally, we denote temporal averages by $\mean{X}_t$, defined over a time interval $[t_1,t_2]$ as
\begin{equation}
\mean{X}_t=\frac{1}{t_2-t_1}\int_{t_1}^{t_2}\mean{X}\,{\rm d}t.
\label{Eq:time_avg}
\end{equation}
The averaging intervals are specified for each diagnostic where appropriate.

\begin{figure*}
	\includegraphics[width=0.99\textwidth]{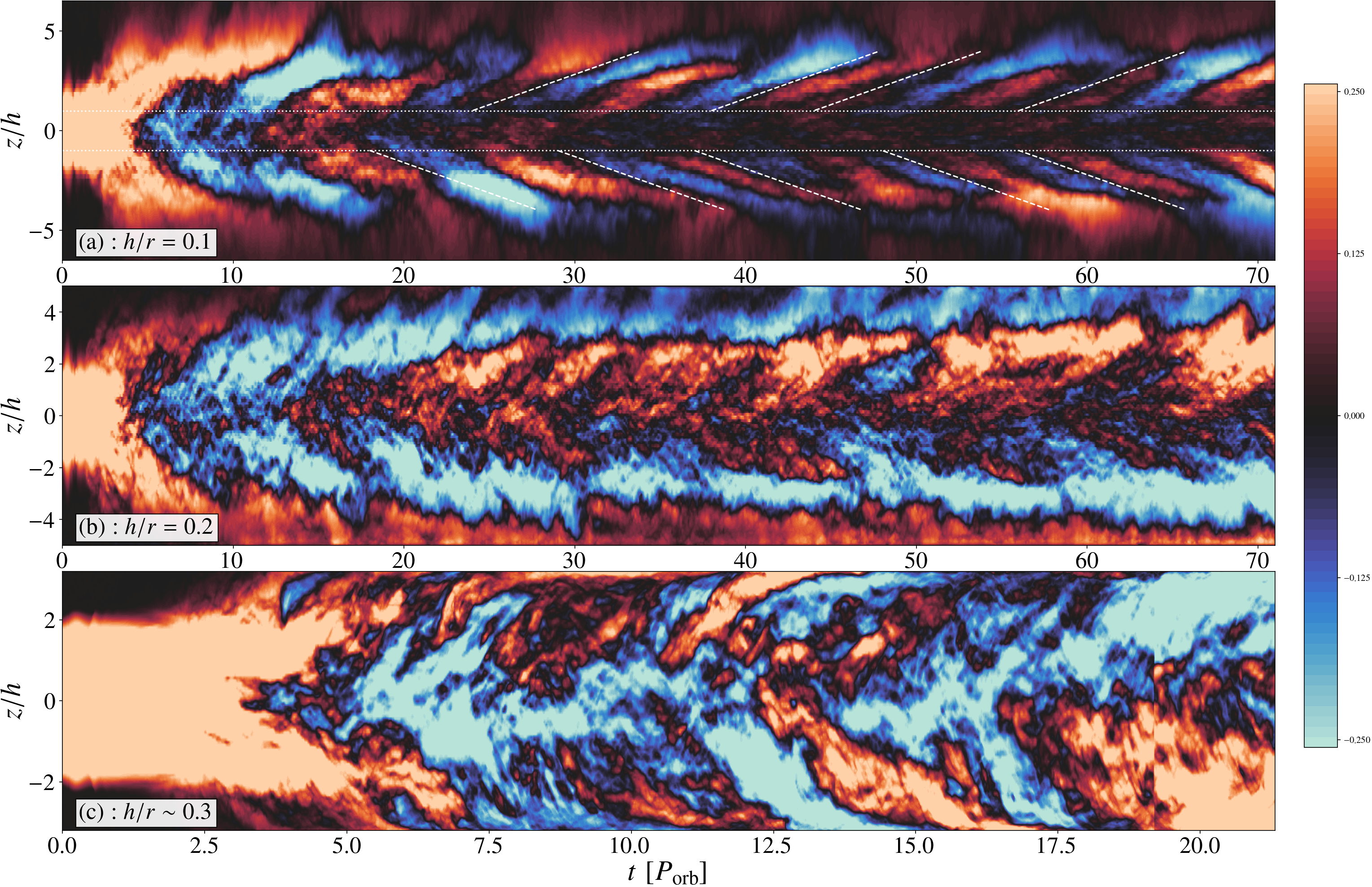}
    \caption{Spacetime diagrams of the azimuthally averaged toroidal 
magnetic field, $\mean{B_\varphi}/B_{\rm ini}$, at $r=20\,r_g$ 
for the three disk thicknesses: (a) $h/r=0.1$, (b) $h/r=0.2$, 
and (c) $h/r\sim0.3$. The vertical coordinate is normalized 
by the thermal scale height $h$, and time by the local orbital 
period $P_{\rm orb}$. In panel (a), the white dashed lines 
show the analytical wavefront trajectories derived in 
Section~\ref{sec:wavefronts}, while the horizontal dotted 
lines mark $|z|=h$. The coherence of the butterfly patterns 
decreases with increasing disk thickness, with the thickest 
disk also exhibiting substantially shorter dynamo cycles.}
    \label{fig:vertical_butterfly}
\end{figure*}

\section{Signatures of wave propagation}
\label{sec:wave_prop}

In this section, we show that the magnetic structures
generated by the MRI dynamo propagate as waves in
the poloidal plane, with wavefronts traveling both
vertically away from the disk midplane and radially
outward through the accretion flow.
We examine how the coherence and characteristic
properties of these waves depend on disk thickness.

\subsection{Vertical propagation}

Figure~\ref{fig:vertical_butterfly} shows $z/h$--$t$ spacetime diagrams of $\mean{B_\varphi}$, normalized to its initial value at the disk midplane, for our three disk thicknesses: (a) $h/r=0.1$, (b) $h/r=0.2$, and (c) $h/r\sim0.3$. The time coordinate is scaled using the local orbital period, $P_{\rm orb}=2\pi\Omega_k^{-1}$, where $\Omega_k$ is the local Keplerian frequency. We evaluate these spacetime diagrams at $r=20 \,r_g$, although we find very similar behavior at other radii. We caution the reader that the thickest simulation was evolved for a shorter duration because it reaches the MAD state rapidly.

All simulations exhibit periodic behavior, with the polarity of the toroidal magnetic field reversing across the disk midplane and propagating vertically outward. However, the coherence of these cycles strongly depends on disk thickness. The clearest cycles are found in the thinnest disk, $h/r=0.1$ (Fig.~\ref{fig:vertical_butterfly}a), which shows a well-defined periodicity of roughly $\sim10 \,P_{\rm orb}$. This is consistent with results from the shearing-box literature \citep{brandenburg_dynamo-generated_1995,davis_sustained_2010,gressel_characterizing_2015,salvesen_accretion_2016} and with other global simulations with limited $\theta$ extent \citep{flock_large-scale_2012,hogg_influence_2018}. In the thinnest disk, we find very limited field strength close to the disk midplane. As shown in section~\ref{sec:meanfield_coeff} and in \cite{jacquemin-ide_thinner_2026}, magnetic field generation is instead strongest a few scale heights above and below the disk midplane. This differs from some shearing-box results \citep{gressel_characterizing_2015}, although it is consistent with others \citep{salvesen_accretion_2016}.

\begin{figure*}
	\includegraphics[width=0.99\textwidth]{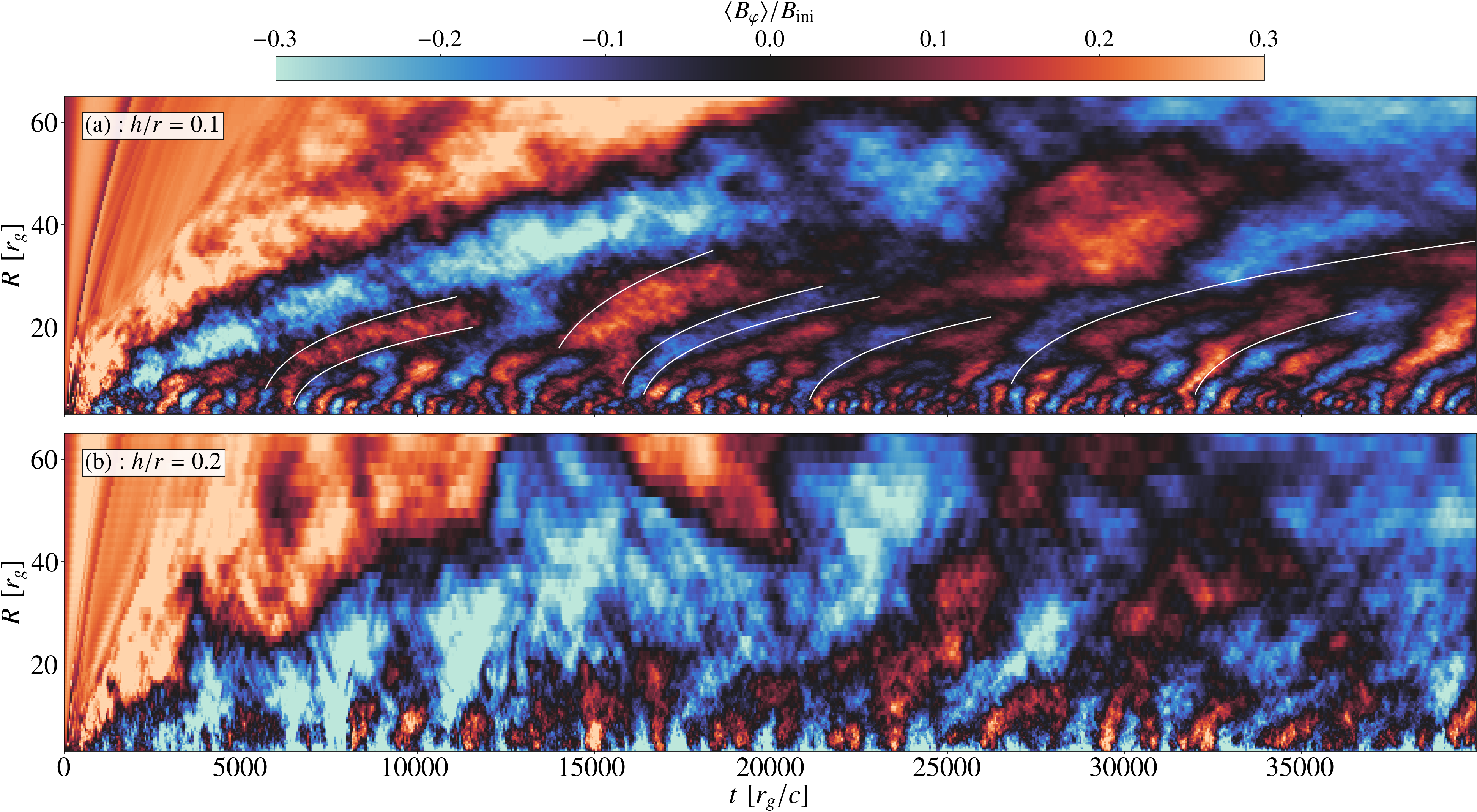}
    \caption{Radial spacetime diagrams of the azimuthally averaged
toroidal magnetic field, $\mean{B_\varphi}/B_{\rm ini}$,
evaluated at $z=2h$ for (a) $h/r=0.1$ and (b) $h/r=0.2$.
The solid white lines in panel (a) show the analytical
wavefront trajectories derived in Section~\ref{sec:wavefronts}.
While both simulations exhibit radially propagating magnetic
structures with alternating polarity, the waves are substantially
more coherent in the thinnest disk, where distinct radial
wave zones can be identified.}
    \label{fig:radial_butterfly_both}
\end{figure*} 

For the intermediate-thickness simulation ($h/r=0.2$), the cycles are more difficult to identify because of the presence of a large-scale magnetic structure associated with a magnetically elevated disk \citep[see discussion in][]{jacquemin-ide_thinner_2026}. Nevertheless, cyclic behavior remains visible near the disk midplane, with a period comparable to that of the thinnest disk, $\sim10 \,P_{\rm orb}$. We attribute the reduced coherence of the cycles to the strong large-scale vertical magnetic field associated with the magnetically elevated state. In particular, the presence of a strong magnetic field in the atmosphere disrupts the otherwise coherent butterfly pattern. A similar effect was identified by \cite{roberts_global_2025}, whose butterfly diagrams were also disrupted by the presence of magnetically elevated structures. This interpretation is consistent with \cite{salvesen_accretion_2016}, who found that the presence of a mean magnetic field produces less coherent cycles than in zero-net-flux simulations.

Finally, the thickest disk simulation also exhibits cyclic behavior, though with significantly less coherence than the thinner disks. This agrees with the results of \cite{hogg_influence_2018}, who found that increasing disk thickness leads to less organized toroidal-field cycles. The main difference, however, is that the cycles are much shorter, with periods of order $\sim1.6P_{\rm orb}$, nearly an order of magnitude shorter than in the thinner disks. Similar rapid cycles have also been reported in other simulations of geometrically thick accretion disks \citep{santhiya_dynamo_2025}.

\subsection{Radial propagation}

We now focus on the two thinner-disk simulations. The radial structure of the toroidal field in the thickest disk was previously studied by \citet{jacquemin-ide_magnetorotational_2024}, where coherent structures were found to extend to $r\sim60r_g$ and to propagate radially.

To characterize the radial propagation of the
toroidal-field structures, we consider
$\mean{B_\varphi}/B_{\rm ini}$ at a fixed latitude
corresponding to $z=2h$, where
\begin{equation}
    B_{\rm ini}(r)=\mean{B_\varphi}(t=0,\theta=\pi/2).
\end{equation}
Normalizing by the initial radial profile removes
the background radial gradient in $\mean{B_\varphi}$
and makes the radial oscillations easier to identify.

Figure~\ref{fig:radial_butterfly_both}(a) shows the resulting $r$--$t$ spacetime diagram for the $h/r=0.1$ simulation, evaluated at $z=2h$. Similar behavior is present at different heights
above and below the disk midplane for $|z|\lesssim6h$,
although the waves become much harder to distinguish
close to the midplane.
This is consistent with the weaker mean magnetic
field near the midplane in Fig.~\ref{fig:vertical_butterfly}(a)
and with our finding in the companion paper
\citep{jacquemin-ide_thinner_2026} that the MRI
dynamo predominantly generates large-scale magnetic
fields in the elevated layers of the disk.

We identify clear outwardly propagating structures
with alternating toroidal polarity, whose characteristic
radial wavelengths are of order the local disk scale
height, $\lambda_r\sim h$.
Individual wavefronts slow down as they propagate
outward, indicating that their radial wavelengths
decrease during propagation.
Examining the temporal spacing between successive
wavefronts reveals distinct radial wave zones
characterized by different oscillation frequencies.
Tentatively, these can be identified around
$r\sim1$--$10r_g$, $10$--$25r_g$, and $25$--$70r_g$,
with progressively lower frequencies at larger radii.
These boundaries should not be interpreted too
strictly, as the overall pattern remains complex,
with multiple waves of different frequencies and
radial wavelengths superimposed.

Figure~\ref{fig:radial_butterfly_both}(b) shows the corresponding
spacetime diagram for the $h/r=0.2$ simulation,
also evaluated at $z=2h$.
Although radially propagating structures are still
present, they are substantially less coherent than
in the $h/r=0.1$ simulation, and we do not identify
the same clear separation into radial wave zones.
The oscillations often appear nearly stationary in
radius or propagate rapidly across a broad radial
range.
At $|z|\gtrsim3h$, the oscillatory behavior becomes
less apparent, with one toroidal-field polarity
tending to dominate, consistent with the emergence
of the magnetically elevated structures identified
in our companion paper
\citep{jacquemin-ide_thinner_2026}.

\section{A mean-field description of the MRI dynamo}
\label{sec:meanfield_all}
\subsection{Closure relations}
\label{sec:meanfield_rey}
To understand the wave propagation observed in Section~\ref{sec:wave_prop}, we develop a mean-field theory for magnetic field generation. This theory is based on the Reynolds-averaged induction equation,
\begin{equation}
\pdv{\vmean{B}}{t}=\vgrad{}\times \left(\vmean{u}\times \vmean{B}+\vEMF \right),
\label{eq:avg_ind}
\end{equation}
where the average is taken over $\varphi$ (see the averaging procedure in Section~\ref{sec:num_meth}). We define the turbulent electromotive force (EMF) as
\begin{equation}
\vEMF = \mean{\delta \mathbf{u}\times \delta \mathbf{B}}.
\label{Eq:avg_induct}
\end{equation}

The turbulent EMF represents the feedback of the turbulent accretion flow onto the mean field. Without a model for the EMF, it is impossible to make further progress in understanding the wave-like behavior described by Eq.~\ref{eq:avg_ind}. One possible approach would be to model the EMF as a collection of linear non-axisymmetric MRI modes, consistent with both the results of the companion paper \cite{jacquemin-ide_thinner_2026} and previous studies \citep{rincon_self-sustaining_2007,lesur_self-sustained_2008,herault_periodic_2011,riols_dissipative_2015,jacquemin-ide_magnetorotational_2024}. Although we believe this approach is more physically motivated and captures important properties of MRI turbulence, such as its subcritical nature, it lies beyond the scope of the present work. Instead, we adopt the more common and tractable approach of constructing a mean-field model for the turbulent EMF.

A widely used model for the turbulent EMF generated by MRI turbulence in shearing boxes is the $\alpha_D$ dynamo model, first introduced in the context of accretion disks by \cite{brandenburg_dynamo-generated_1995}. Its coefficients have since been measured in several studies \citep{gressel_mean-field_2010,gressel_characterizing_2015,hogg_influence_2018,dhang_shedding_2023}. Within this framework,
\begin{equation}
\mathcal{E} =
    \alpha_D\mean{B_\varphi}\mathbf{e}_\varphi
    -\eta\mean{\mathbf{J}}.
\label{eq:clos}
\end{equation}
where $\alpha_D$ is the dynamo coefficient, $\eta$ is the turbulent resistivity, and $\vmean{J}=\nabla\times\vmean{B}$ is the mean current density. The $\alpha_D$ term couples the evolution of the radial magnetic field to the toroidal magnetic field, while the reverse coupling is naturally provided by the large-scale shear. The turbulent resistivity represents the transfer of large-scale magnetic energy into turbulence.

In the following subsection, we measure the
mean-field coefficients $\alpha_D$ and $\eta$,
which we then use in Section~\ref{sec:wave_theory}
to develop a theory for the radial and vertical
propagation of dynamo waves.

\subsection{Measurement of mean-field coefficients}
\label{sec:meanfield_coeff}

\begin{figure}
	\includegraphics[width=\columnwidth]{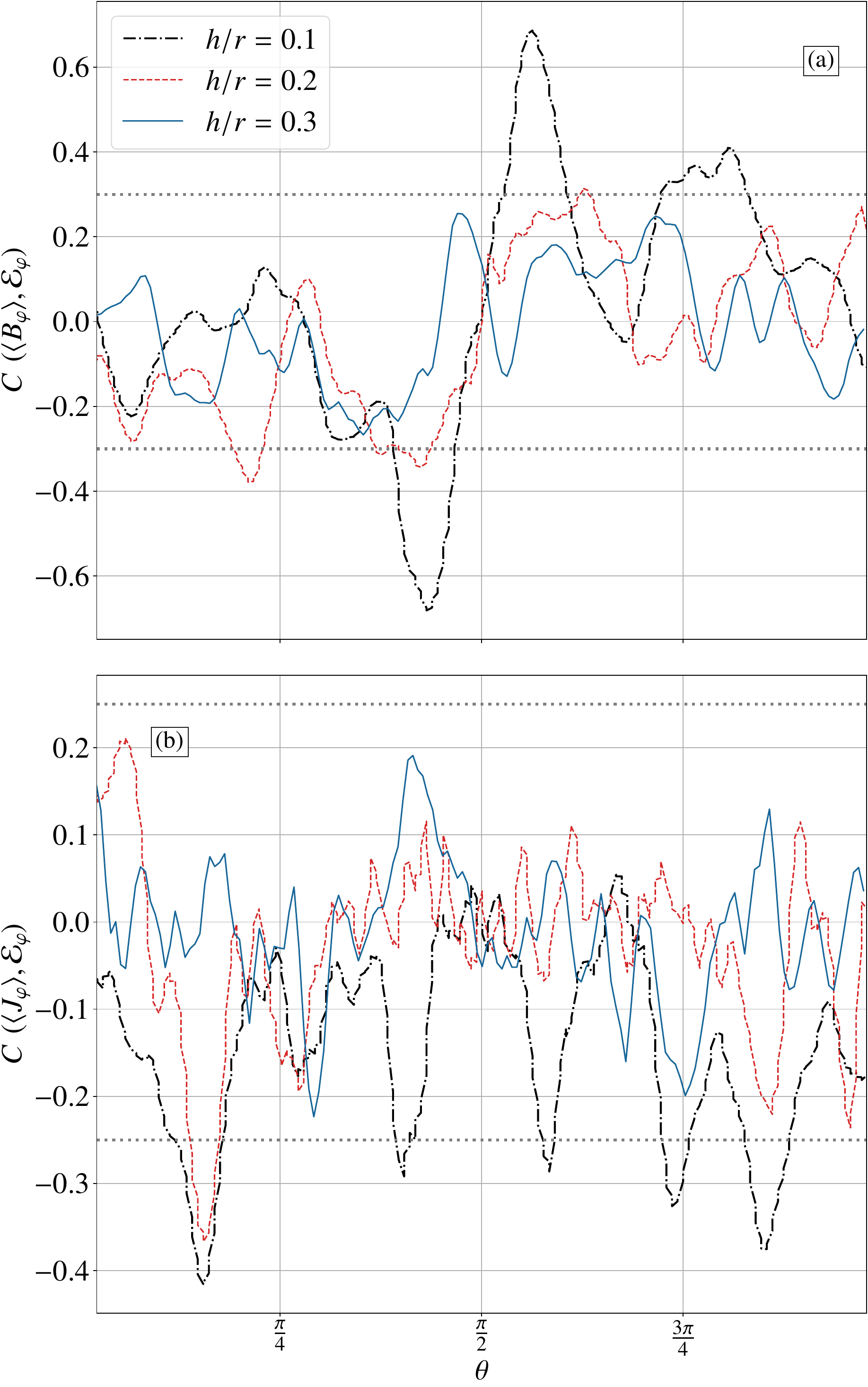}
    \caption{Vertical profiles of the normalized
correlations between (a) the toroidal turbulent
EMF and the mean toroidal magnetic field and
(b) the toroidal turbulent EMF and the mean
toroidal current density, evaluated at
$r=20\,r_g$ for the three disk thicknesses.
In panel (b), the contribution of the $\alpha_D$
term to the EMF has been subtracted for the
$h/r=0.1$ simulation only.
The horizontal dotted lines indicate the adopted
correlation thresholds, $|C|=0.3$ and $|C|=0.25$
in panels (a) and (b), respectively.
Only the thinnest disk exhibits extended regions
of strong correlations consistent with the
adopted mean-field closure.}
    \label{fig:correlation}
\end{figure} 

In this section, we measure the mean-field coefficients introduced in our closure model for the MRI dynamo (see Section~\ref{sec:meanfield_rey}). To do so, we follow the methodology of \cite{jacquemin-ide_magnetorotational_2024}, though within a simplified framework that neglects time-lagged behavior. For simplicity, we also restrict the analysis to the $\varphi$ component of Eq.~\ref{eq:clos}.

{We first compute the correlations between mean-field
quantities linked through a turbulent transport
coefficient using the normalized correlation function,}
\begin{equation}
\label{eq:cor}
C(X,Y) =
\frac{\int\limits^{t_2}_{t_1}
X(t')Y(t')\,\mathrm{d}t'}
{\sqrt{\int\limits^{t_2}_{t_1}
X^2(t')\,\mathrm{d}t'
\int\limits^{t_2}_{t_1}
Y^2(t')\,\mathrm{d}t'}}.
\end{equation}
{Here, $X$ and $Y$ correspond to combinations of
$\mathcal{E}_\varphi$, $\mean{J_\varphi}$, and
$\mean{B_\varphi}$.
To isolate the resistive contribution to the EMF,
we introduce}
\begin{equation}
\label{eq:residual_emf}
    \mathcal{E}_{\varphi,\rm res}
    = \mathcal{E}_\varphi-\alpha_D\mean{B_\varphi},
\end{equation}
{where $\alpha_D$ is estimated from the correlation
between the toroidal EMF and magnetic field (see Eq.~\ref{eq:alpha_val}).
Thus, $C(\mean{B_\varphi},\mathcal{E}_\varphi)$
probes the $\alpha_D$ term, while
$C(\mean{J_\varphi},\mathcal{E}_{\varphi,\rm res})$
probes the resistive term in Eq.~\ref{eq:clos}.}

{In Fig.~\ref{fig:correlation}, we show these
correlations for the three different disk thicknesses,
evaluated at $r=20\,r_g$.
The horizontal dotted lines mark the adopted
correlation thresholds, $|C|=0.3$ for the
$\alpha_D$ term and $|C|=0.25$ for the resistive
term, reflecting the weaker correlations obtained
for the latter.}

{For the correlation between the toroidal EMF and
the toroidal magnetic field, which probes the
$\alpha_D$ effect, Fig.~\ref{fig:correlation}(a)
shows that $|C|\geq0.3$ only in the thinnest disk
simulation ($h/r=0.1$), within the regions
$0.1\lesssim|\theta-\pi/2|\lesssim0.35$.
The two thicker disk simulations ($h/r\geq0.2$)
do not exhibit sufficiently strong correlations
between $\mean{B_\varphi}$ and $\mathcal{E}_\varphi$
for an $\alpha_D$ closure to provide a meaningful
description of magnetic-field generation.
This is consistent with the results of
\cite{jacquemin-ide_magnetorotational_2024}, who
found that alternative mean-field closures, such
as a time-delayed shear-current effect or a
stochastic $\alpha_D$ effect, better described
poloidal field generation in thicker disks.
However, \cite{jacquemin-ide_magnetorotational_2024}
did not find correlations as strong as those
obtained here for the $\alpha_D$ model in the
thinnest disk simulation.}

Since $\alpha_D$ cannot be reliably estimated in the
two thicker disks, we only subtract its contribution
to the EMF in the $h/r=0.1$ simulation.
Figure~\ref{fig:correlation}(b) shows that the resulting
correlation is predominantly negative in the regions
where the $\alpha_D$ effect operates, as expected for
positive turbulent diffusivity, though weaker than
that associated with the $\alpha_D$ effect
($\sim 0.3$ versus $\sim 0.7$).
No similarly extended regions of strong anticorrelation
are found in the thicker disks.
Similar profiles are recovered at other radii within
$10\,r_g\leq r\leq35\,r_g$.

\begin{figure*}
	\includegraphics[width=\linewidth]{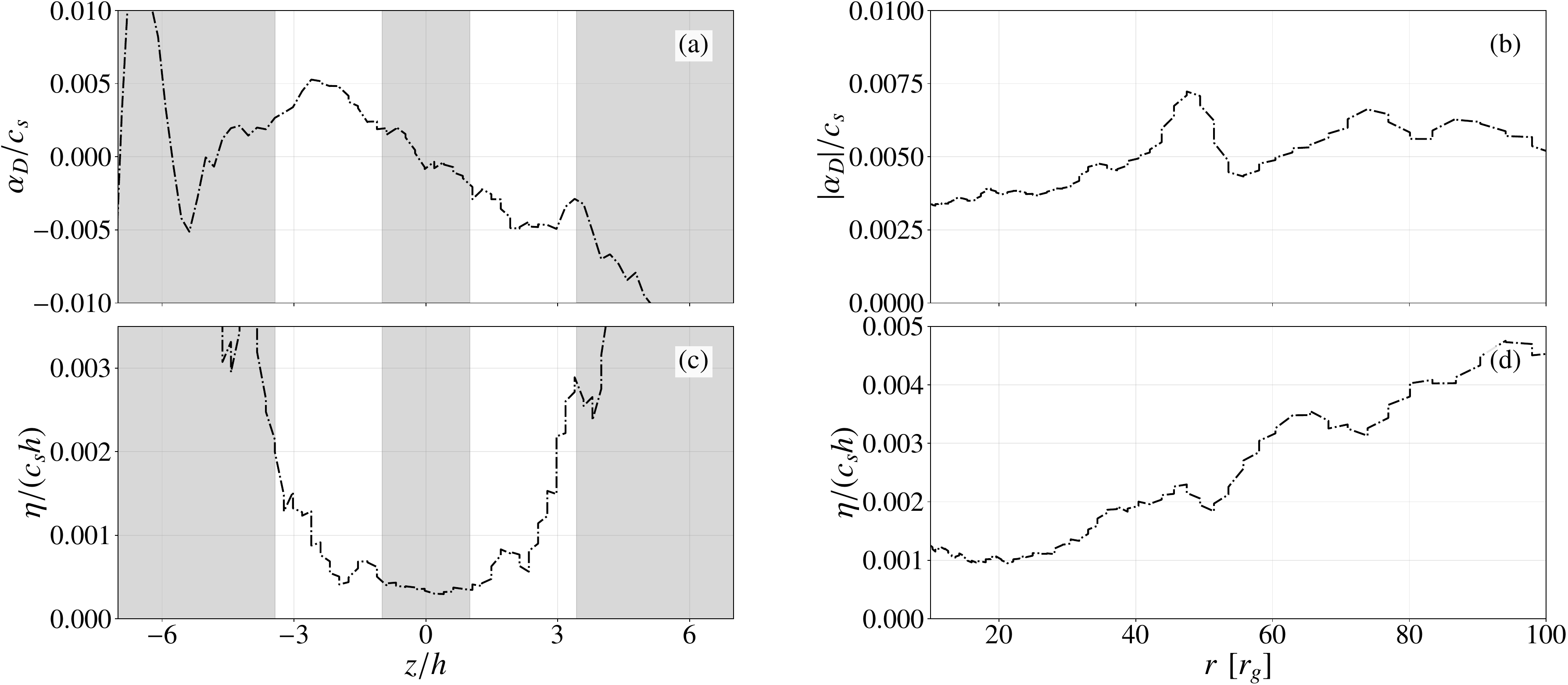}
    \caption{Vertical (a,c) and radial (b,d) profiles
of the normalized dynamo coefficient,
$\alpha_D/c_s$ (a,b), and turbulent resistivity,
$\eta/(c_s h)$ (c,d), for the $h/r=0.1$
simulation.
The vertical profiles are evaluated at
$r\simeq20\,r_g$, with the shaded regions indicating
where the correlations are insufficiently strong
to reliably estimate the mean-field coefficients.
The resistivity is estimated after subtracting
the $\alpha_D$ contribution to the turbulent EMF,
and its absolute value is shown.
The radial profiles are obtained by averaging
over the unshaded regions in both hemispheres,
taking the absolute value of $\alpha_D$ to avoid
cancellation.
Both normalized coefficients exhibit a relatively
weak radial dependence in the inner disk, motivating
the self-similar scalings adopted in our wave
theory.}
    \label{fig:all_etaalpha}
\end{figure*} 

{We conclude that, for our thinnest disk simulation
($h/r=0.1$), the correlations are sufficiently
strong to estimate the mean-field coefficients
$\alpha_D$ and $\eta$ using}
\begin{align}
\label{eq:alpha_val}
\alpha_D &\simeq
\frac{\int\limits^{t_2}_{t_1}
\mathcal{E}\hatin{\varphi}(t')
\mean{B\hatin{\varphi}}(t')\,\mathrm{d}t'}
{\int\limits^{t_2}_{t_1}
\mean{B\hatin{\varphi}}^2(t')\,\mathrm{d}t'},
\\
\eta &\simeq
\left|
\frac{\int\limits^{t_2}_{t_1}
\mathcal{E}^{\rm res}\hatin{\varphi}(t')
\mean{J\hatin{\varphi}}(t')\,\mathrm{d}t'}
{\int\limits^{t_2}_{t_1}
\mean{J\hatin{\varphi}}^2(t')\,\mathrm{d}t'}
\right|,
\end{align}
{where the coefficients are evaluated at each
radius and latitude.
Although the inferred resistivity is
predominantly positive in the regions of interest,
locally negative values are also obtained, as
previously reported in MRI turbulence
\citep{dhang_shedding_2023}.
We therefore adopt its absolute value, an
approximation supported by the agreement between
our wave theory and the simulations
(Section~\ref{sec:validation}).

In Fig.~\ref{fig:all_etaalpha}(a,c), we show
$\alpha_D/c_s$ and $\eta/(c_s h)$, respectively,
as functions of $z/h$ evaluated at $r=20\,r_g$.
We also highlight the regions where the correlation
functions $C$ are largest, namely
$1\lesssim |z/h|\lesssim 3.5$.
We find that $\alpha_D$ changes sign across the
disk midplane and follows an approximately linear
profile near it. Within the regions where our
measurements are reliable, however, the profile
exhibits broad extrema, reaching
$|\alpha_D|/c_s\simeq 5\times10^{-3}$.
The overall vertical structure of $\alpha_D$ and
its amplitude are consistent with previous
mean-field measurements of MRI turbulence in
shearing boxes
\citep{brandenburg_dynamo-generated_1995,
gressel_characterizing_2015,
gressel_finite-time_2022,
dhang_shedding_2023}.
The relatively weak vertical dependence around
these extrema motivates our subsequent
approximation of a vertically constant $\alpha_D$
within each hemisphere.

In our simulations, $\alpha_D$ is positive in the
southern (lower) hemisphere and negative in the
northern (upper) hemisphere.
This sign distribution differs from the shearing-box
results of
\cite{gressel_characterizing_2015,gressel_finite-time_2022},
but is consistent with the findings of
\cite{brandenburg_dynamo-generated_1995},
\cite{dhang_shedding_2023}, and the global simulations
of \cite{hogg_influence_2018}.
As we show in Section~\ref{sec:wave_theory},
the measured sign of $\alpha_D$ is consistent with
dynamo waves propagating away from the disk
midplane in both hemispheres.

{The vertical profile of the turbulent resistivity
$\eta$ broadly resembles an inverted Gaussian,
as commonly observed in MRI turbulence
\citep[][and references therein]{guilet_transport_2012}.
Within the regions where our measurements are
reliable, we find characteristic values of
$\eta/(c_s h)\sim10^{-3}$.
In the following, we neglect the vertical
dependence of $\eta$ and adopt this characteristic
value.
The measured values are smaller than several
previous estimates by a factor of $\sim3$--$5$
\citep{guan_turbulent_2009,lesur_turbulent_2009,
gressel_characterizing_2015}.
However, some of these studies consider stronger
net poloidal magnetic fields threading the disk
midplane than are present in our simulations
\citep{jacquemin-ide_thinner_2026}.
Our estimates are instead closer to those obtained
by \cite{fromang_turbulent_2009}.}

In Fig.~\ref{fig:all_etaalpha}(b,d), we show the radial profiles of $\alpha_D/c_s$ and $\eta/(c_s h)$. These profiles are obtained by averaging $\eta$ and $\alpha_D$ over the angular range $0.1 \lesssim |\theta-\pi/2| \lesssim 0.35$ (accounting for the sign change in $\alpha_D$ to avoid artificial cancellation). The resulting quantities are then normalized by $c_s$ and $c_s h$, respectively.

Once normalized, $\alpha_D$ exhibits a relatively flat radial profile, aside from some noise that is likely associated with large-scale effects, such as global magnetic field transport \citep{jacquemin-ide_thinner_2026}. The radial profile of $\eta/(c_s h)$ is less flat and shows a mild increase with radius. We attribute this trend to the outer disk still relaxing toward turbulent equilibrium; as shown in \cite{jacquemin-ide_thinner_2026}, the local relaxation timescale is $\sim 250\,\Omega_k^{-1}$.

In the following, we assume that the radial profiles of $\alpha_D/c_s$ and $\eta/(c_s h)$ are constant. This simplification allows us to construct a wave propagation model for the behavior described in Section~\ref{sec:wave_prop}, which we will compare with numerical results to validate both the theory and the inferred coefficients.

\section{Basic mean-field theory for radially propagating dynamo waves}
\label{sec:wave_theory}

Given that mean-field dynamo theory can describe vertical magnetic patterns in local simulations of the MRI \citep[e.g.,][]{BburgSoko2002}, we adopt a similar framework to help understand their radial propagation in global simulations. Our starting point is the simplest possible model, as then (rough) agreement with the simulation data will best demonstrate the applicability of the mean-field concept. We hence dispense with memory effects, complicated tensor expressions for the dynamo coefficients, the shear current effect, etc.~\citep[e.g.,][]{brandenburg_advances_2018}.  

Our assumptions include the following: (a) the MRI is producing a sea of small-scale fluctuations on scales less than the scale height $h$, (b) a mean-field dynamo grows out of the fluctuations on scales of order $h$ or longer, but these and their driving  mechanism can be still categorised as `local' and described in a shearing box (situated off the midplane), (c) the mean-field dynamo takes the form of travelling wavetrains in the poloidal plane, (d) the global propagation of these waves can be described by a type of `ray theory', by which the waves' local characteristics can be used as the basis to explain their global properties, and (e) we remain in the kinematic regime. One notable property of the model is that it separates the small-scale MRI dynamo from the large-scale magnetic field patterns, which might emerge, in principle, from any form of disk turbulence and thus need not be classified as a form of MRI. 

As mentioned above, our analysis connects to previous work limited to vertically stratified shearing boxes \citep{BburgSoko2002,gressel_mean-field_2010,gressel_characterizing_2015}. These studies dispensed with radially varying dynamo modes, as they grow more slowly. But it is worth emphasising that in global disk models \emph{all} modes must exhibit radial variation and thus must propagate both radially and vertically. Separately, our global analysis should be compared with work on mean field dynamos in galactic disks \citep[e.g.,][]{Parker1971,Soward1978,Roberts1992}, though this usually assumes the modes are standing waves in the vertical, rather than travelling waves.

\subsection{Model equations, scales, and dispersion relation}

 We consider field generation in a shearing sheet model of an accretion disk arising from small-scale turbulence, the latter's effects approximated by a mean-field alpha coefficient $\alpha_D$ and a turbulent diffusivity $\eta$. We neglect the slow accretion flow through the disk, but retain the orbital differential rotation, which is quantified by the shear rate $S=-r d\Omega/dr$. 

 The evolution of large-scale axisymmetric magnetic field is governed by the three components of the induction equation
\begin{align}
\d_t B_x &= -\alpha_D \d_z B_y +  \eta \nabla^2 B_x, \\
\d_t B_y &= \alpha_D\left(\d_z B_x - \d_x B_z   \right) -S B_x + \eta\nabla^2 B_y, \\
\d_t B_z &= \alpha_D \d_x B_y +\eta \nabla^2 B_z, 
\end{align}
where $x,\,y,$ and $z$ correspond to the radial, azimuthal, and vertical and it is assumed that $\alpha_D$ and $\eta$ do not vary on the short spatial scales characteristic of the local model. (They are permitted to vary on longer global scales of order the disk radius.) 

We Fourier decompose the magnetic field perturbation so that it is $\propto \exp (\iii \KK\cdot\x + \mu t)$, for a wavevector $\KK=\ex K_x+\ez K_z$ and a growth rate $\mu$. It is then easy to show that the eigenvector polarisation is
\begin{equation} \label{polar}
\frac{B_x}{B_y} = -\frac{i K_z \alpha_D}{\mu+ \eta K^2}, \qquad \frac{B_z}{B_y} = \frac{i K_x \alpha_D}{\mu+ \eta K^2},
\end{equation}
and the dispersion relation is
\begin{equation}
(\mu+ \eta K^2)^2 = \iii K_z S\alpha_D + \alpha_D^2 K^2,
\end{equation}
where $K^2=K_x^2+K_z^2$.  

The problem supports a single characteristic spatial scale, the `dynamo length', $\ell_D = \eta/|\alpha_D|$, plus two characteristic temporal scales, the orbital period $1/S$ and the `dynamo time', $t_D= \eta/\alpha_D^2$. In the following, we pin the evolution on the dynamo scales and thus define the dimensionless growth rate and wavevectors:
$$ s = \mu t_D, \qquad \kk = \KK \ell_D .  $$
This introduces the dimensionless `dynamo parameter' $D\equiv \alpha_D^2/(\eta S)$, which is simply the ratio of the orbital time to the dynamo time. The adoption of the mean-field approach is founded on a separation of scales between the slow large-scale dynamo and the fast background turbulence. But this turbulence (if MRI-driven) occurs on the orbital time. Hence, we expect that $D \ll 1$. Moreover, if we assume a self-similar disk model, so that
$\alpha_D\propto c_s$ and $\eta\propto c_s h$
(see Section~\ref{sec:meanfield_coeff}),
then $D$ is independent of cylindrical disk radius,
though it can vary with height.

In addition, we may estimate the relative size of the dynamo length compared to the disk scale height $h$. We find
\begin{equation}
\frac{\ell_D}{h} \sim \frac{\eta S}{|\alpha_D | c_s} \sim \frac{\mathcal{M}}{D},
\end{equation}
in which we have defined a `turbulent Mach number' $\mathcal{M}=|\alpha_D |/c_s$. The dynamo must be contained within the disk,
so that $\ell_D<h$, yielding the constraint
$\mathcal{M}<D$. Thus a necessary condition to invoke a mean-field MRI dynamo model in a disk is simply $\mathcal{M} <   D\ll 1$.

In these variables, the dispersion relation transforms to the relatively simple
\begin{equation} \label{dyn}
(s+k^2)^2 = \iii D^{-1}\text{sgn}(\alpha_D) k_z + k^2.
\end{equation}
The governing parameters are $D$, in addition to the two wavenumbers $k_x$ and $k_z$. Importantly, if $D$ is independent of radius, so is the underlying dimensionless dynamo problem. Finally, in what follows, we assume $\alpha_D>0$ to ease the notation. For negative $\alpha_D$, replace $k_z$ below with $-k_z$.

\subsection{Local dynamo modes}

It is straightforward to numerically plot the solutions of Eq.~\eqref{dyn}. Typically, there is growth on an interval of $k_z$ with a well-defined maximum growth rate. Larger $k_x$ leads to weaker growth, and for $k_x\gtrsim k_z$ no growth is possible. Rather than provide a comprehensive analysis, below we just produce relevant analytic results to help the comparison with the simulations.

\subsubsection{Marginal modes}
\label{sec:marginal_mode}

First, suppose $s= -\iii\varpi$, for real $\varpi$, and so the mode only propagates without growing. The imaginary part of the dispersion relation yields the wave frequency: $\varpi= -k_z/(2k^2D)$. Inserting this into the real part gives:
$ 4D^2 k^6(1-k^2) + k_z^2 =0.$
Recognising that $D\ll1$, there are two ways
to balance this equation, from which we obtain
a small and a large critical $k_z$, circumscribing the interval of growth. We are only interested in the larger bound and thus assume $k\gg 1$, while also setting $k_x\ll k_z$. We hence find the solution $|k_z|\approx (2D)^{-1/3}\equiv k_c$: growth only occurs on sufficiently long scales, i.e., when $|k_z| < k_c$.\footnote{Growing modes are thus well within the so called `shear dominated limit', used by previous authors \citep{BburgSub2005, Rincon2019}.} The corresponding frequency, in this limit, is $\varpi_c= (2D)^{-2/3}\text{sgn}(-k_z)$. 

\subsubsection{Fastest growing modes}
\label{sec:faster_growing}

Recognising that growing modes must satisfy $|k_z |<k_c\propto D^{-1/3}$ (for sufficiently small $k_x$), we find that in Eq.~\eqref{dyn} the last term on the right hand side is subdominant, as long as $k_z$ is not too small (i.e. approaches a value $\sim D$). Immediately, the dispersion relation can be solved:
\begin{equation} \label{newdisp}
s= \pm e^{\iii \pi/4} D^{-1/2} k_z^{1/2} - k_z^2-k_x^2.
\end{equation}
Keeping $k_x$ fixed, and taking the positive sign, fastest growth occurs when
\begin{equation} \label{kxfast}
|k_z | = (32D)^{-1/3} \equiv k_\text{max},
\end{equation}
which is independent of $k_x$, and the maximum growth rate is
 \begin{equation}
 s_\text{max}= 3\cdot 2^{-10/3} D^{-2/3}-k_x^2.
 \end{equation}
As mentioned earlier, for sufficiently large $k_x$ there is no growth at all. This occurs when $| k_x |=k_{xc}\propto D^{-1/3}\propto k_\text{max}$. Finally, the frequency of fastest growth corresponds to $\varpi= (4D)^{-2/3}\text{sgn}(-k_z)$.
 
\subsection{Dynamo waves traversing global scales}

While it is well established that dynamo waves travel vertically, their (local) analysis has usually assumed that $k_x=0$, as then kinematic growth is maximised. However, a vanishing local radial wavenumber means that the mode possesses \emph{global} radial structure, possibly forming a standing wave in radius \citep[cf., the MRI;][]{latter_local_2015} or a travelling wavetrain \citep[cf., the vertical shear instability, VSI;][]{Svanberg2022}, with the simulations of Section \ref{sec:wave_prop} indicating the latter is preferred. 

In this subsection we construct a basic theory for the radial propagation of dynamo waves in global disks. Our starting assumptions include the following: (a) the global disk structure evolves on a timescale slower than the waves, and thus each mode possesses a fixed frequency, $\omega\equiv \iii\, \text{Im}(\mu) = \varpi/t_D$; and (b) there is a separation of scales 
$K_z^{-1} < h < K_x^{-1} < R$, so that the preceding local analysis holds approximately at each radius that the wave traverses. While an analogy with the VSI \citep[and diskoseismology, generally; e.g.,][]{Ogilvie1998} is useful, our dynamo modes are not standing waves vertically; the disk's density structure does not act as a waveguide. Instead, modes propagate upward, dissipate in the corona, and are replaced by new wavetrains emerging from the midplane. Hence, there must be a constant supply of (growing) perturbations, presumably supplied by the fund of MRI turbulence itself \citep[note that such a source is also required by the VSI;][]{Ogilvie2025}.

\subsubsection{Wave zones}
\label{sec:wave_zones}
Initially, suppose a dynamo wave is seeded at some radius $R_0$ with fixed frequency $\omega_0$. From Eq.~\eqref{newdisp}, this sets $k_z$ approximately: $k_z \approx 2D \varpi^2_0$. (In addition, if the wave is to grow most efficiently, we expect $k_x\ll k_z$.) It is unlikely that this starting value for $k_z$ achieves maximum growth; in fact, let us assume that $| \omega_0 | <  \omega_\text{peak}(R_0)$, where $\omega_\text{peak}= 2^{-4/3}D^{1/3} S(R)$ is the frequency of fastest growth at a given radius (cf. Section \ref{sec:faster_growing}), and is importantly a decreasing function of $R$. 

Let the wave propagate radially outward, growing as it does so. This growth will accelerate until it hits its maximum at a location $R_\text{peak}$, given by $|\omega_0 |=\omega_\text{peak}(R_\text{peak})$. It is here that the dynamo wave can extract the most energy from the underlying turbulent flow.   

As the wave propagates away from this `sweet spot', it will grow less vigorously until it hits the radius of marginal stability, $R_c$. For $k_x\ll k_z$, this is given by $|\omega_0 |=\omega_c\equiv 2^{-2/3}D^{1/3}S(R_c)$ (cf.\ Section \ref{sec:marginal_mode}). Beyond this radius the wave decays rapidly, and so this radius delimits the region this particular wave lives in. 

Finally, we must ensure that our wave fits into the vertical extent of the disk, i.e. $K_z \gtrsim 1/h$, and thus $k_z= K_z\ell_D \gtrsim D^{-1}\mathcal{M}$. This requires $|\omega_0| \gtrsim 2^{-1/2}  \mathcal{M}^{1/2} S(R)$, which provides a minimum radius (for a given wave of given $\omega_0$), within which there can be no wave propagation. We label this radius $R_\text{min}$. 

In summary, for a given wave of frequency $\omega_0$,
we have the hierarchy of radii,
$R_{\min}<R_{\rm peak}<R_{\rm c}$,
which describes the wave's permitted propagation zone,
between $R_{\min}$ and $R_{\rm c}$, with the largest
amplitudes expected around $R_{\rm peak}$.


\subsubsection{Wave speeds and wave fronts}
\label{sec:wavefronts}
The above analysis assumed that $k_x\ll k_z$ and used the approximate dispersion relation Eq.~\eqref{newdisp}. However, the latter is unable to capture the slow radial propagation of modes; in fact, it predicts the radial group velocity to be zero. We hence return to the exact relation \eqref{dyn}, which accounts for the weak dependence of $\varpi$ on $k_x$. 

After some straightforward algebra, and then adoption of $k\lesssim D^{-1/3}$, the radial group velocity is 
\begin{equation}v_{gr}=d\varpi/dk_x\approx 2^{-1/2}D^{1/2}|k_z|^{-1/2} k_x, 
\end{equation}
which is small ($<D^{2/3}$). The radial phase velocity, on the other hand, is $v_{pr} = \varpi/k_x$.

The two wavenumbers, $k_x$ and $k_z$, are not independent. In a travelling wave of fixed frequency $\omega_0$, and thus $\varpi_0=\omega_0 t_D$, from Eq.~\eqref{dyn} the wavenumbers must satisfy the relation
\begin{equation} \label{pol}
k_x^2 +k_z^2 = \frac{k_z^2 - 4 D^2\varpi_0^4}{4D^2 \varpi_0^2}, 
\end{equation}
throughout the wave's evolution. Note, especially, that at each radius this relation will evolve because $\varpi_0 \propto t_D(R)$. 

One can interpret Eq.~\eqref{pol} as fixing one wavenumber and leaving the other as a free parameter, possibly determined by the initial conditions. As dynamo growth favours disturbances with $k_x\ll k_z$, $k_z\sim D^{-1/3}$, and $\varpi\sim D^{-2/3}$, we still expect $k_z= -2D \varpi^2_0$ to leading order. Thus we adopt the following form of the vertical wavenumber, with a small correction we can control, $k_z^2= 4D^2\varpi_0^4+ \varepsilon D^4\varpi_0^6$, where $\varepsilon$ is a free order-one tuning parameter. The radial wavenumber can then be obtained, and we find $k_x^2\approx (\varepsilon-4) D^2 \varpi^4$, and thus $k_x^2/k_z^2 = (\varepsilon-4)/4$, which can be made as small as required. It is important to note that the local theory does not distinguish between waves travelling radially outward or inward. 

If we assume $\varepsilon$ is fixed by the initial conditions (similarly to the vertical quantum number in diskoseismology), then we can determine the radial variation of both $k_x$ and $k_z$. In fact, if $D$ is independent of radius, we find that $k_x, k_z \propto \Omega^{-2}$, which permits us to calculate the radial propagation of wave-crests. Denoting by $R(t)$ the radial location of a given wave-crest, its evolution is described by $dR/dt= \omega_0/K_x$, which is easily solved once $h=h(R)$ is specified. Similarly, the vertical propagation of magnetic field (the classical butterfly patterns) may also be determined from $dz/dt = \omega_0/K_z$, once $\alpha_D=\alpha_D(z)$ is specified. 

\subsubsection{Saturation, nonlinear effects, and other limitations}
\label{sec:theory_lims_satur}
The theory sketched out above should be regarded as a `zeroth order' approximation, with the focus on broad-brush comparison with MRI simulations. A more sophisticated asymptotic formalism could be developed, possibly involving a more natural framing with complex wavenumbers, which might draw on earlier work in the galactic and solar context \citep[e.g.,][]{Soward1992,  Kuzanyan1995, Meunier1997}. However, the fundamentally 2D nature of the MRI-wave propagation introduces novel difficulties.

Perhaps the most obvious limitation of the theory is that it is purely kinematic. There is no opportunity for the dynamo waves to affect the small-scale MRI by changing $\alpha_D$ and $\eta$. Typically, dynamo growth would be marginalised by this tuning. That said, there may be insufficient time for the waves to effect this change. And, via their radial propagation, the modes can `saturate linearly', simply by propagating through and then beyond their regions of growth (see Section \ref{sec:wave_zones}).  

Rather than influencing the underlying MRI turbulence,
perhaps it is more likely that the modes excite MHD waves
in the disk, e.g., magnetic inertial and/or buoyancy waves,
which could drain energy from the growing and travelling
dynamo modes. But it is also possible that couplings of
this sort could exacerbate growth, such as via magnetic
buoyancy. Indeed, in Section~\ref{sec:consequences}, we show
that the dynamo waves are accompanied by a dynamical
response of the disk atmosphere, even though their
propagation can be understood within our kinematic
framework. Whether this dynamical response feeds back
onto the growth and saturation of the dynamo modes
remains an open question, which we leave to future work.

\section{Validation of wave propagation theory}
\label{sec:validation}
In this section, we validate the theory derived above by comparing its predictions for the propagation of dynamo waves in space and time, the amplitude ratio $\mean{B_r}/\mean{B_\varphi}$, and the phase lag between the radial and toroidal magnetic fields against the GRMHD simulations presented in Section~\ref{sec:wave_prop}. In particular, we test whether dynamo waves with the predicted frequencies propagate within their expected radial and vertical zones. The agreement provides a direct test of the mean-field wave model developed in the previous section.

 \begin{figure*}
	\includegraphics[width=0.99\textwidth]{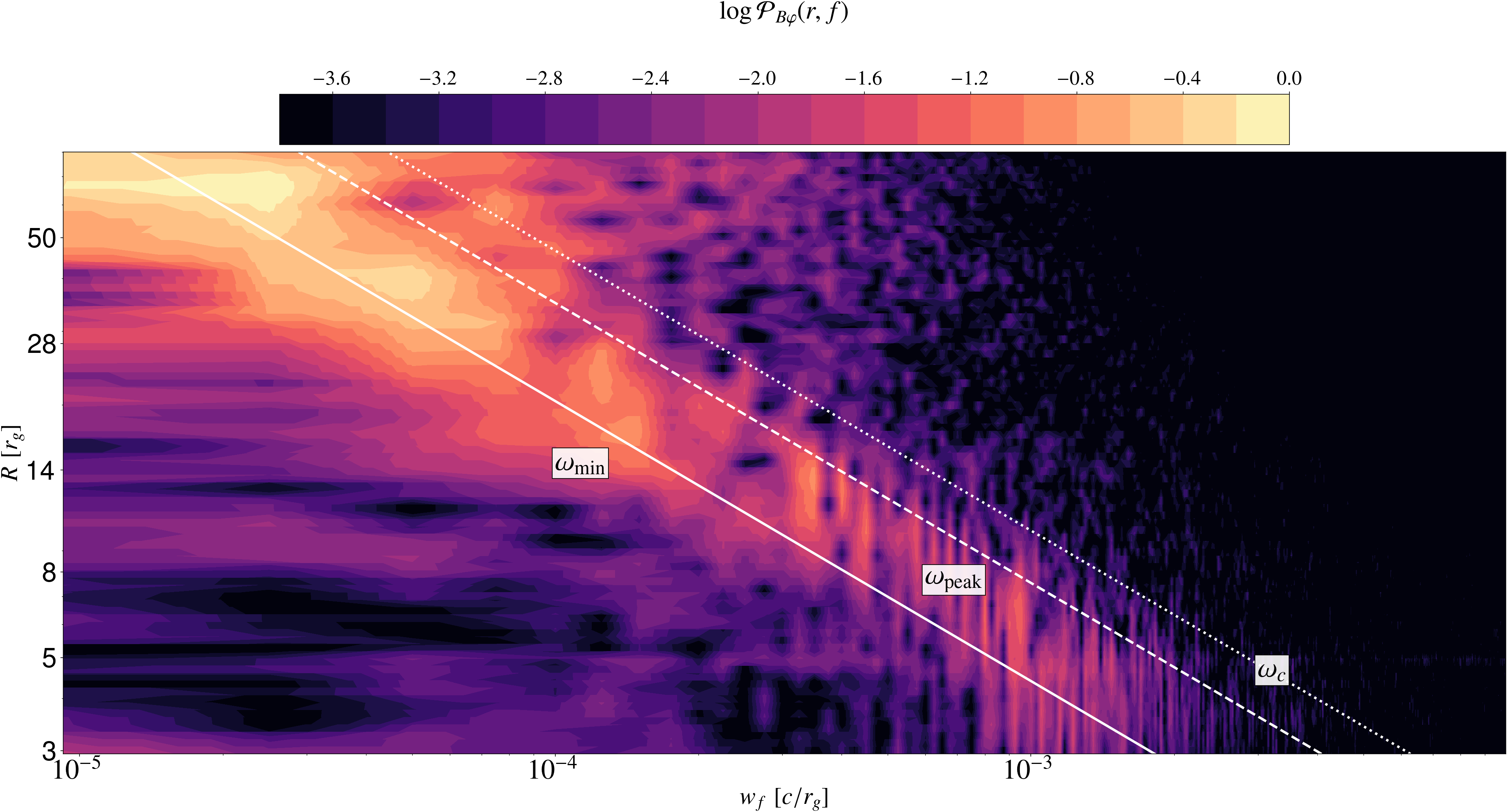}
    \caption{Radial distribution of the temporal power spectrum of the
azimuthally averaged toroidal magnetic field in the
$h/r=0.1$ simulation. The solid, dashed, and dotted white
lines correspond to the theoretical frequencies
$\omega_{\rm min}$, $\omega_{\rm peak}$, and
$\omega_{\rm c}$, respectively. The enhanced magnetic
power is broadly confined within the theoretically
predicted wave propagation zones, while the frequency
of fastest growth approximately follows the ridge of
maximum power.}
    \label{fig:radial_periodogram}
\end{figure*} 
\subsection{Wave zones and periodograms}

To simplify the comparison with the numerical data, we neglect
the vertical dependence of $\alpha_D$ and $\eta$ and adopt their
characteristic values in the regions where the corresponding
correlation coefficients are largest. We find
$|\alpha_D|\simeq3\times10^{-3}c_s$, giving
$\mathcal{M}\sim3\times10^{-3}$. The turbulent resistivity  can be approximated as
$\eta\simeq10^{-3}c_sh$. These estimates give $D\sim10^{-2}$.
Thus, the consistency condition $\mathcal{M}<D\ll1$ is
satisfied, and the corresponding dynamo length scale is
$\ell_D\lesssim h$.

Adopting these values for the mean-field coefficients and
assuming Keplerian rotation, such that $S=(3/2)\Omega$,
the characteristic frequencies derived in
Section~\ref{sec:wave_theory} become
\begin{align*}
    \frac{\omega_{\rm min}}{\Omega_{\rm in}}
    &= 0.058\left(\frac{r}{r_{\rm in}}\right)^{-3/2},\\
    \frac{\omega_{\rm peak}}{\Omega_{\rm in}}
    &= 0.13\left(\frac{r}{r_{\rm in}}\right)^{-3/2},\\
    \frac{\omega_{\rm c}}{\Omega_{\rm in}}
    &= 0.20\left(\frac{r}{r_{\rm in}}\right)^{-3/2},
\end{align*}
where $r_{\rm in}$ is the reference radius and
$\Omega_{\rm in}$ is the corresponding Keplerian angular
frequency.

To compare the predicted frequencies with the simulations,
we compute the temporal Fourier transform of the azimuthally
averaged magnetic field at each radius, evaluated at
$z=2h$, as in
Fig.~\ref{fig:radial_butterfly_both}(a). We define
\begin{equation}
    \widehat{B}_Q(r,w) =
    \mathcal{F}_t\left[
        \frac{\mean{B_Q}(r,t)}{B_{\rm ini}(r)}
    \right],
    \label{eq:def_fourier_B}
\end{equation}
where $\mathcal{F}_t$ denotes the Fourier transform in time,
$w$ is the frequency variable, and $Q$ denotes the magnetic
field component. As in Section~\ref{sec:wave_prop}, $B_{\rm ini}$ is the initial
radial profile of $\mean{B_\varphi}$ at the disk midplane.
The corresponding power spectrum is given by
\begin{equation}
    \mathcal{P}_Q(r,w) =
    \left|\widehat{B}_Q(r,w)\right|^2.
    \label{eq:def_powspect}
\end{equation}

Figure~\ref{fig:radial_periodogram} shows the power spectrum
of the toroidal magnetic field,
$\log\mathcal{P}_\varphi(r,w)$, for the $h/r=0.1$ simulation.
A clear band of enhanced power extends over a broad range
of radii, identifying the dominant oscillation frequencies
of $\mean{B_\varphi}$. Within this band, we identify
structures extending over a range of radii at fixed
frequencies, consistent with the radially propagating
dynamo waves described in Section~\ref{sec:wave_prop}. Interestingly, the
periodogram reveals substantially more distinct waves than
are readily apparent in the corresponding $r$--$t$ spacetime
diagram, where only a few of the most prominent waves can
be visually identified. This difference is likely due in
part to the logarithmic scale of the periodogram, which
makes weaker waves more apparent.

We overplot the theoretical minimum frequency permitted by
the vertical extent of the disk, $\omega_{\rm min}$, the
frequency of fastest growth, $\omega_{\rm peak}$, and the
critical frequency above which no growth is expected,
$\omega_{\rm c}$. The collection of dynamo waves is broadly
bounded by $\omega_{\rm min}$ and $\omega_{\rm c}$, as
predicted by the theory, while $\omega_{\rm peak}$ closely
follows the ridge of maximum power. At larger radii
($r\gtrsim15\,r_g$), the predicted frequencies slightly
overestimate those measured in the simulations. This may
be related to the limited duration of the simulation, as
the longest-period modes are sampled by relatively few
oscillation cycles.

Overall, the agreement demonstrates that the simple wave
theory successfully captures the characteristic frequencies
and radial extent of the dynamo waves observed in the
simulations. A similar periodogram was presented in
\cite{hogg_testing_2016}, but was not interpreted in terms
of radially propagating dynamo waves.

\subsection{Magnetic polarization}

\begin{figure}
    \includegraphics[width=\columnwidth]{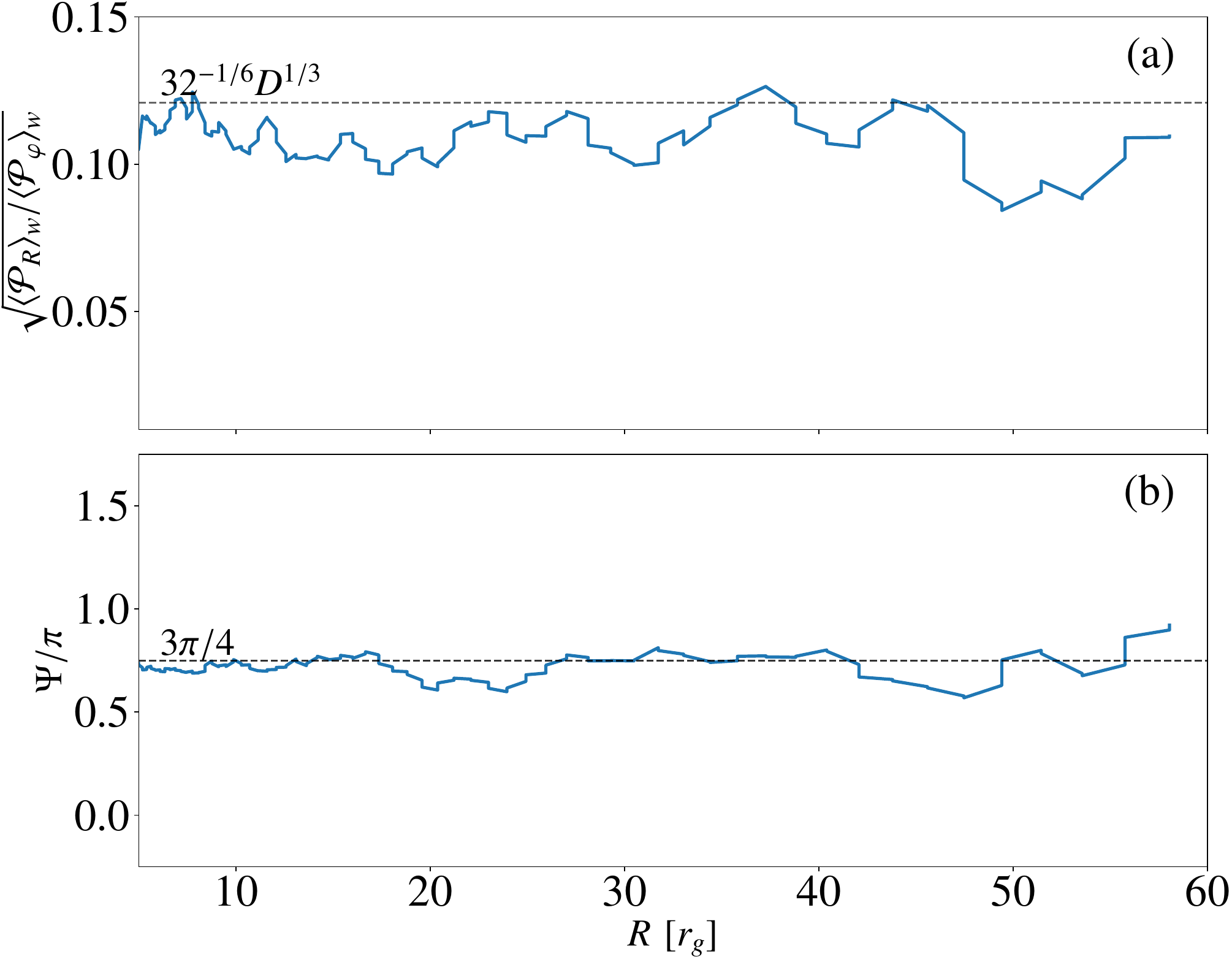}
    \caption{
    Polarization of the radial and toroidal magnetic field
    components as a function of cylindrical radius $R$ in
    the $h/r=0.1$ simulation.
    (a) Ratio of the root-mean-square amplitudes of the
    radial and toroidal magnetic fields, computed from
    their temporal power spectra.
    (b) Power-weighted circular average of the phase
    difference between the two magnetic field components.
    The dashed horizontal lines show the theoretical
    predictions for the fastest-growing dynamo modes,
    adopting $D=10^{-2}$.
    }
    \label{fig:mag_phase}
\end{figure}

The polarization of the waves propagating in our simulations
can be estimated from Eq.~\ref{polar}. Using Eq.~\ref{dyn}
to simplify the denominator and assuming that the waves
correspond to the fastest-growing modes, such that
$|k_z|\approx(32D)^{-1/3}$, we obtain
\begin{equation}
    \frac{B_x}{B_y}\simeq
    32^{-1/6}D^{1/3}e^{-3i\pi/4},
\end{equation}
for the ratio of the radial and toroidal fields, and
\begin{equation}
    \frac{B_z}{B_y}\simeq
    32^{1/6}k_xD^{2/3}e^{-3i\pi/4},
\end{equation}
for the ratio of the vertical and toroidal fields.
The latter relation provides a direct estimate of the
radial wavenumber $k_x$. With the phase convention
adopted below, the theory predicts a phase difference
of $3\pi/4$ between the toroidal field and each of the
poloidal field components.

We estimate the amplitude ratios of the magnetic field
components from the power spectra defined in
Eq.~\ref{eq:def_powspect}. Specifically, we compute
\begin{equation}
    \sqrt{
        \frac{\mean{\mathcal{P}_Q}_w}
             {\mean{\mathcal{P}_\varphi}_w}
    },
    \label{eq:mag_amplitude_ratio}
\end{equation}
where $Q=R$ or $z$, and $\mean{X}_w$ denotes an average
over frequency space. This quantity measures the ratio
of the root-mean-square amplitudes of the corresponding
magnetic field components. As for the periodograms,
the magnetic fields are evaluated at
$z=2h$.

To estimate the phase difference between the magnetic
field components, we first compute the frequency-dependent
phase difference from the complex cross-spectrum,
\begin{equation}
    \Psi_Q(r,w) =
    \arg\left[
        \widehat{B}_\varphi(r,w)
        \widehat{B}_Q^*(r,w)
    \right],
    \label{eq:frequency_phase}
\end{equation}
where $X^*$ denotes the complex conjugate. Since the phase
is a periodic quantity, a direct arithmetic average can
produce misleading results when the phases lie on either
side of the phase-wrapping boundary. We therefore perform
a circular average, weighting the contribution of each
frequency by the power spectrum of the toroidal magnetic
field. We define the complex quantity
\begin{equation}
    Z_Q(r) =
    \frac{
        \mean{\mathcal{P}_\varphi(r,w)
        e^{i\Psi_Q(r,w)}}_w
    }{
        \mean{\mathcal{P}_\varphi(r,w)}_w
    }.
    \label{eq:complex_phase_average}
\end{equation}
The resulting power-weighted circular average of the
phase difference is then given by
\begin{equation}
    \Psi_Q(r) = \arg[Z_Q(r)]\pmod{2\pi},
    \label{eq:circular_phase_average}
\end{equation}
which we express in the interval $[0,2\pi]$.
Weighting by $\mathcal{P}_\varphi$ ensures that the
measured phase difference is primarily determined by the
frequencies carrying most of the power in the toroidal
magnetic field, which is dominated by the dynamo waves
identified in Fig.~\ref{fig:radial_periodogram}.

In addition to the mean phase difference, we characterize
the dispersion of the phases across frequency space
through the phase concentration,
\begin{equation}
    \mathcal{C}_Q(r) = |Z_Q(r)|.
    \label{eq:phase_concentration}
\end{equation}
This quantity ranges from zero to unity, with unity
corresponding to identical phases across all contributing
frequencies, while values close to zero indicate that
the contributions from different phases largely cancel.
The phase concentration thus provides a measure of how
well defined the power-weighted mean phase difference is. 

Figure~\ref{fig:mag_phase}(a) shows the amplitude
ratio of the radial and toroidal magnetic fields
alongside the theoretical prediction,
$32^{-1/6}D^{1/3}$.
The agreement is particularly good within
$R\lesssim35\,r_g$, where the measured ratio
typically differs from the prediction by less
than $\sim20\%$.
Remarkably, the corresponding phase difference
(Fig.~\ref{fig:mag_phase}b) remains close
to the theoretical prediction of $3\pi/4$ over
nearly the entire radial range explored. This characteristic phase difference was previously
identified in stratified shearing-box simulations
and interpreted as a signature of an $\alpha\Omega$
dynamo \citep{brandenburg_dual_2008}.
Our results demonstrate that this phase relationship
also holds for dynamo waves propagating over global
radial scales.

For the vertical magnetic field
(Fig.~\ref{fig:Bz_mag}a), the measured
amplitude ratio generally lies between the
predictions for $k_x=0.6$ and $k_x=1$, suggesting
a characteristic radial wavenumber of $k_x\simeq0.8$.
This implies a radial length scale of order the
disk scale height, consistent with the radial
correlation length of the poloidal magnetic field
measured in \cite{jacquemin-ide_thinner_2026},
although the magnetic structures studied there
are advected inward, whereas the waves studied
here propagate outward.
The measured phase difference
(Fig.~\ref{fig:Bz_mag}b) also approaches
$3\pi/4$ at intermediate radii
($15\lesssim R/r_g\lesssim45$), but exhibits
substantial fluctuations within $R\lesssim15\,r_g$.

These fluctuations are reflected in the phase
concentration (Fig.~\ref{fig:phase_concentration}).
While $\mathcal{C}_R\simeq0.8$--$0.95$ throughout
most of the inner $40\,r_g$,
$\mathcal{C}_z\simeq0.1$--$0.4$ within
$R\lesssim15\,r_g$, increasing to
$\mathcal{C}_z\simeq0.6$--$0.85$ at intermediate
radii.
Thus, the fluctuations in the inner disk reflect
the absence of a well-defined phase relationship
across the dominant frequencies, rather than
necessarily indicating a systematic departure
from the theoretical prediction.
We speculate that this behavior may be related
to the large-scale transport of poloidal magnetic
flux \citep{jacquemin-ide_thinner_2026},
which can modify the evolution of the vertical
magnetic field independently of the local dynamo.

Overall, the agreement in both amplitude ratios
and phase differences provides strong support
for the wave theory developed in
Section~\ref{sec:wave_theory}, which reproduces
the polarization of all three magnetic field
components over a substantial radial extent
of the accretion flow.
\begin{figure}
    \includegraphics[width=\columnwidth]{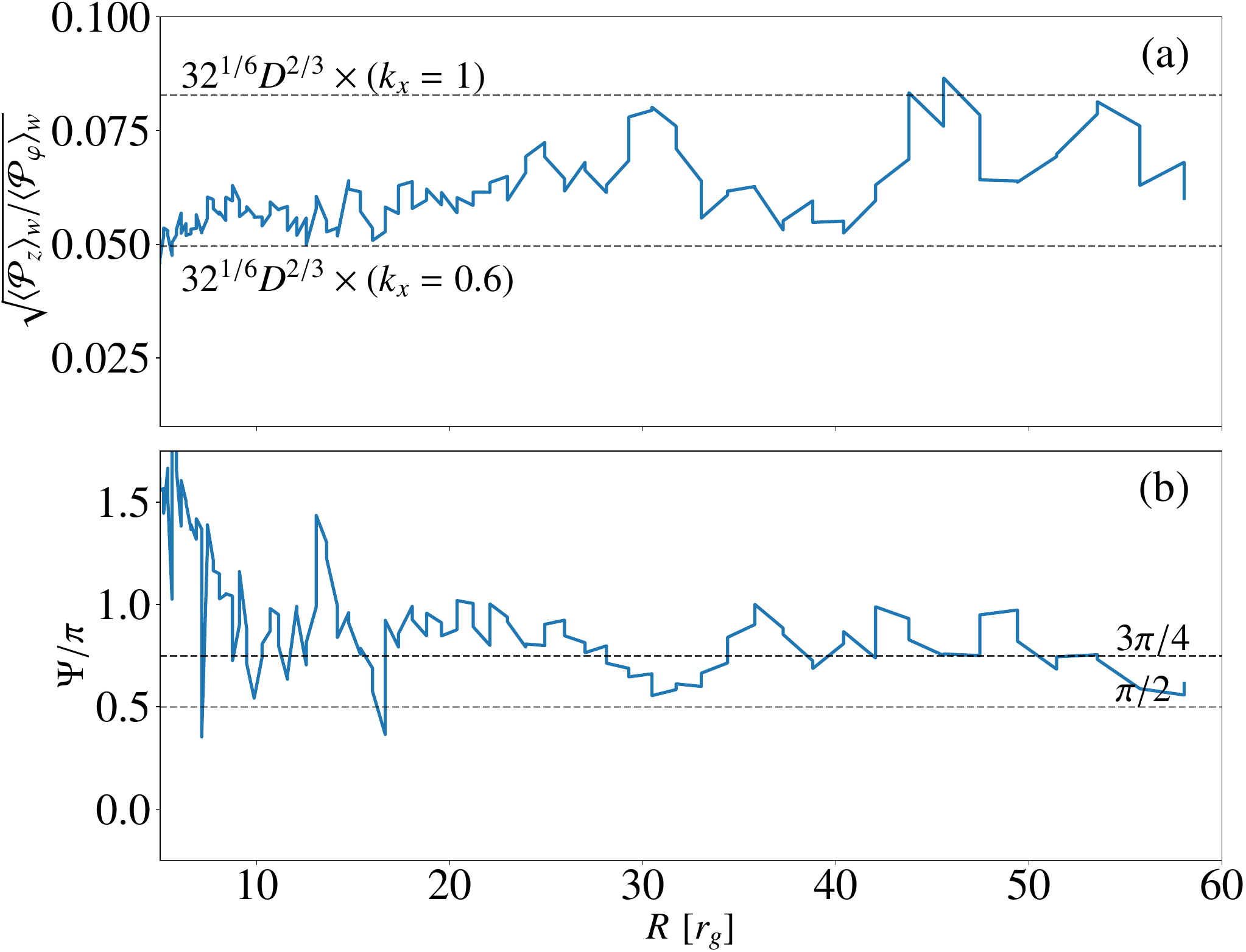}
    \caption{
    Same as Fig.~\ref{fig:mag_phase}, but for the vertical
    and toroidal magnetic field components.
    (a) Ratio of the root-mean-square amplitudes of the
    vertical and toroidal magnetic fields. The dashed
    horizontal lines show the theoretical predictions
    for dimensionless radial wavenumbers $k_x=0.6$ and
    $k_x=1$, adopting $D=10^{-2}$.
    (b) Power-weighted circular average of the phase
    difference between the vertical and toroidal magnetic
    fields. The theoretical phase difference of $3\pi/4$
    is recovered over a broad range of radii, although
    the phase exhibits substantially larger fluctuations
    in the innermost regions of the accretion flow.
    }
    \label{fig:Bz_mag}
\end{figure}

\begin{figure}
    \includegraphics[width=\columnwidth]{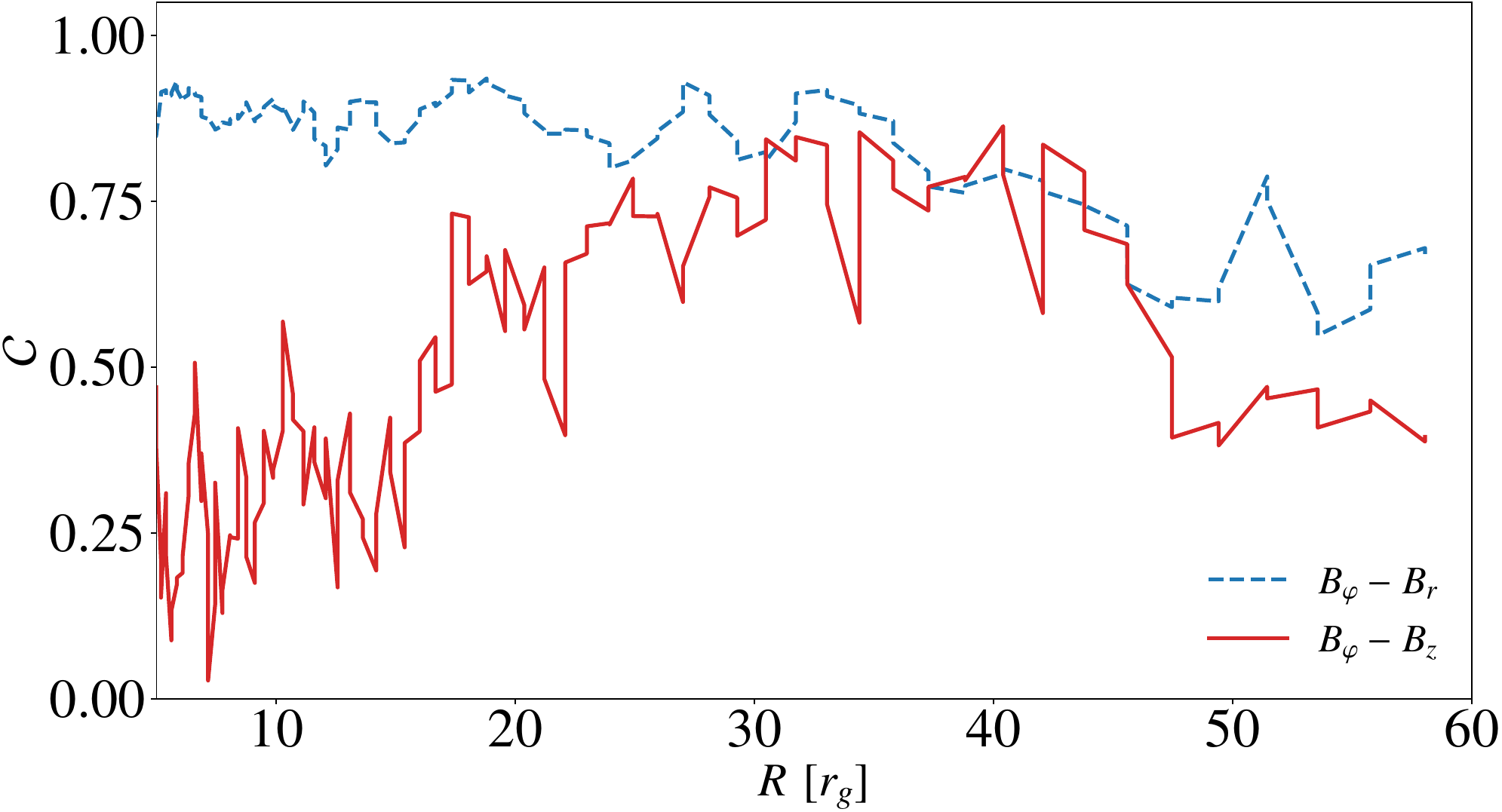}
  \caption{
    Radial profiles of the power-weighted phase concentration
    between the toroidal and radial magnetic fields (blue dashed)
    and between the toroidal and vertical magnetic fields
    (red solid), as defined in Eq.~\ref{eq:phase_concentration}.
    While the phase relationship between the radial and
    toroidal magnetic fields remains well defined throughout
    most of the accretion flow, the phase concentration
    associated with the vertical magnetic field decreases
    substantially in the innermost regions.
    }
    \label{fig:phase_concentration}
\end{figure}

\subsection{Wave fronts and radial wavenumbers}
We now use the wave phase velocities derived in
Section~\ref{sec:wavefronts} to predict the radial
and vertical trajectories of individual wavefronts
and compare them with the spacetime diagrams
presented in Section~\ref{sec:wave_prop}.
Assuming that $D$ and $\mathcal{M}$ are independent
of radius, and adopting
$\ell_D=\mathcal{M}D^{-1}h$,
$t_D=(DS)^{-1}$, and $h=0.1R$,
we solve ${\rm d}R/{\rm d}t=\omega_0/K_x$.
We adopt the inner disk radius as the unit of
length and the orbital frequency at that radius
as the unit of inverse time, and, taking $K_x>0$,
find
\begin{equation}
R(t) = R_i\left[1+  \frac{27\mathcal{M}}{40\omega_0 R_i^3\sqrt{\varepsilon-4}}(t-t_i)\right]^{1/3}
\end{equation}
where the crest is at $R=R_i$ at $t=t_i$. 

We use this expression to compute several radial wavefronts, which are overplot in Fig.~\ref{fig:radial_butterfly_both}(a) as solid white lines. We adopt $\omega_0=\omega_{\rm peak}(R=R_i)$ and $\varepsilon-4=0.5$. The resulting trajectories closely follow the evolution of the toroidal magnetic field over a broad radial range, demonstrating that this simple model successfully captures the radial propagation of the waves.

We note, however, that the adopted value of $\varepsilon$ implies a slightly different estimate of $k_x$ than the one inferred from the measured ratio $B_z/B_y$. Specifically, we obtain $k_x\simeq0.35k_z\approx1.6$, approximately a factor of two larger than the previous estimate. 

We now turn to the vertical propagation of the waves. Integrating
\begin{equation}
\frac{\mathrm{d}z}{\mathrm{d}t}=\frac{\omega_0}{K_z}
=-\alpha_D\frac{S}{2\omega_0},
\end{equation}
requires an estimate of the dynamo coefficient $\alpha_D$. Figure~\ref{fig:all_etaalpha}(a) shows that $\alpha_D$ is approximately constant within the region where our measurements are reliable, namely $h\lesssim|z|\lesssim3h$. Assuming a constant $\alpha_D$ yields the linear trajectory
\begin{equation}
\frac{z(t)}{h}=\pm\mathcal{M}\frac{S}{2\omega_0}(t-t_i)\Omega_k\pm\frac{z_i}{h},
\end{equation}
where we take $z_i=h$, corresponding to the lower boundary of the region where the approximation for $\alpha_D$ is valid.

The resulting analytical wavefronts are overplotted on the butterfly diagrams in Fig.~\ref{fig:vertical_butterfly}(a) as white dashed lines; we also show $|z|=h$ as horizontal dotted lines. We find excellent agreement between the predicted trajectories and the observed vertical propagation of the toroidal magnetic field, providing further support for the wave theory developed in this work.

We emphasize that the vertical wavefront
trajectories are particularly sensitive to the
vertical dependence of $\alpha_D$.
While a vertically constant $\alpha_D$ yields
linear trajectories, an approximately linear
dependence on $z$ would instead yield exponential
trajectories.
The agreement obtained here thus further supports
our approximation of a vertically constant
$\alpha_D$ within the wave propagation region.

\section{Consequences of dynamo waves for disk-atmosphere variability}
\label{sec:consequences}
\begin{figure*}
    \includegraphics[width=0.99\textwidth]{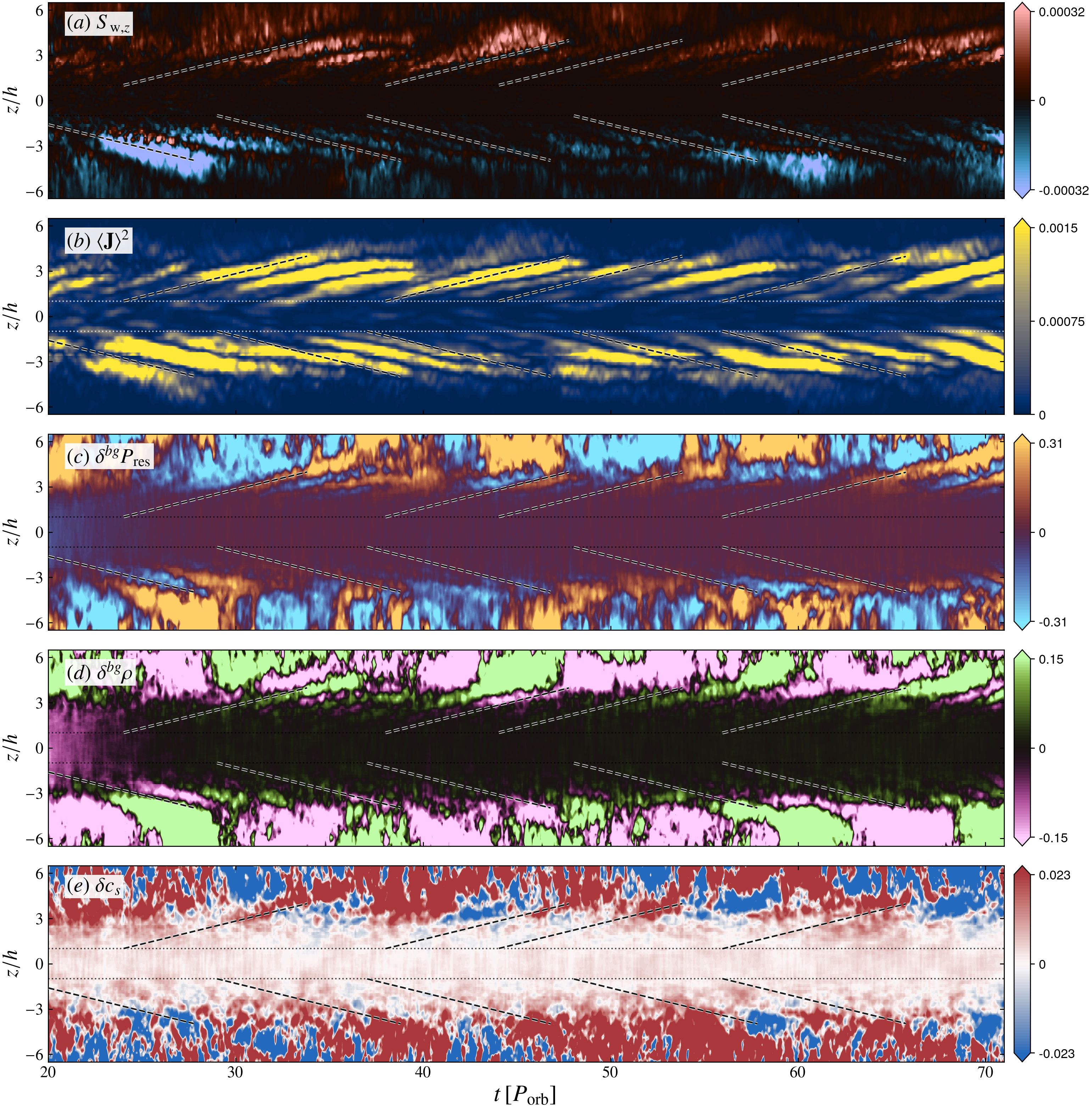}
    \caption{
    Spacetime diagrams of magnetic and thermodynamic quantities at
    $r=20r_g$ for the $h/r=0.1$ simulation.
    (a) Vertical component of the wave-associated Poynting flux,
    $S_{{\rm w},z}$.
    (b) Squared mean current density, $\mean{\mathbf{J}}^2$.
    (c) Relative fluctuations of the residual pressure,
    $\delta^{\rm bg}\hat P_{\rm res}$.
    (d) Relative density fluctuations,
    $\delta^{\rm bg}\hat\rho$.
    (e) Relative isothermal sound-speed fluctuations,
    $\delta\hat c_s$.
    The superscript ${\rm bg}$ indicates that the slowly
    evolving background has been removed.
    Dashed lines indicate the predicted dynamo-wave trajectories,
    while the dotted horizontal lines mark $|z|=h$.
    Coherent magnetic structures propagate into the atmosphere
    and are accompanied by fluctuations in its pressure,
    density, and sound speed.
    }
    \label{fig:current}
\end{figure*}

Beyond their role in generating and sustaining
large-scale magnetic fields, MRI dynamos may also
contribute to the vertical transport of magnetic
energy into the disk atmosphere, potentially
influencing coronal heating and variability \citep{miller_formation_2000,blackman_coronae_2009,blaes_dissipation_2011,begelman_accretion_2015}. Motivated by this possibility, we investigate whether
the coherent MRI dynamo waves identified above
transport magnetic energy into the disk atmosphere
and whether they imprint their coherent variability
on its magnetic and thermodynamic properties.

\subsection{Magnetic consequences}

To quantify the magnetic-energy transport associated with MRI dynamo waves, we consider the contribution to the Poynting flux arising from the turbulent electromotive force, $\boldsymbol{\mathcal{E}}=\mean{\delta\mathbf{u}\times\delta\mathbf{B}}$. In the magnetic-field units adopted here, this contribution is given by
\begin{equation}
    \mathbf{S}_{\rm w}
    = \mean{\mathbf{B}}\times\boldsymbol{\mathcal{E}}.
\end{equation}
We focus on its vertical component,
$S_{{\rm w},z}=-\sin\theta\,S_{{\rm w},\theta}$.

Figure~\ref{fig:current}(a) shows a spacetime
diagram of $S_{{\rm w},z}$ at $r=20\,r_g$. The flux is predominantly directed away from the midplane in both hemispheres and exhibits coherent structures propagating vertically along the dynamo-wave trajectories identified in Fig.~\ref{fig:vertical_butterfly}(a). This transport may contribute to the formation of the magnetically elevated atmosphere identified in \citet{jacquemin-ide_thinner_2026}, providing a complementary mean-field perspective on the large-scale magnetic-field generation and transport investigated there through Fourier decomposition.

We also examine the squared mean current density, $\mean{\mathbf{J}}^2$. Figure~\ref{fig:current}(b) shows strong current enhancements associated with the vertically propagating dynamo waves, preferentially near reversals of the toroidal magnetic field where its spatial gradients become particularly strong. This suggests that dynamo cycles may organize regions of enhanced current density in the disk atmosphere, potentially modulating magnetic reconnection, particle acceleration, and the associated high-energy emission. Although $\mean{\mathbf{J}}^2$ is not a direct measure of dissipation in our ideal-MHD simulations, these structures may identify preferential sites of magnetic-energy conversion and coronal heating.

To investigate whether the outward transport of magnetic
energy and its associated variability persist on global
radial scales, we integrate the Poynting flux over conical
surfaces at fixed $|z/r|$, summing the contributions
from both hemispheres,
\begin{equation}
    L_{\rm w}(t) = 2\pi\int_{r_1}^{r_2} r
    \left[S_{{\rm w},z}(z>0)-S_{{\rm w},z}(z<0)\right]
    {\rm d}r,
\end{equation}
where $r_1$ and $r_2$ delimit the radial integration
domain. For $5<r/r_g<40$, the time-averaged power
is positive and increases with height, with
$\mean{L_{\rm w}}_t/(\mean{\dot{M}}_t c^2)
\simeq 0.03\%$, $0.07\%$, and $0.14\%$ at
$|z/r|=0.20$, $0.24$, and $0.34$, respectively,
where $\dot{M}$ is measured at $r=5r_g$.

We characterize the variability of this power through
its fractional rms,
\begin{equation}
    \sigma_{\rm w} =
    \frac{\sqrt{\mean{L_{\rm w}^2}_t-\mean{L_{\rm w}}_t^2}}
    {\mean{L_{\rm w}}_t}.
\end{equation}
For the three heights considered, we find
$\sigma_{\rm w}\simeq40$--$48\%$ when integrating over
$5<r/r_g<15$, decreasing only to $\sim32$--$35\%$
when extending the integration to $5<r/r_g<40$.
This relatively modest decrease can partly be attributed
to the radial concentration of the Poynting flux, with
$\sim60$--$65\%$ of the mean power originating within
$15r_g$.

Interestingly, the temporal power spectrum of $L_{\rm w}$
exhibits several narrow peaks superimposed on a broadband
spectrum. Since most of the power originates in the inner
disk, we expect the spectral signatures of the dynamo
waves at these radii to be particularly prominent.
Indeed, several peaks occur at frequencies consistent
with twice the oscillation frequencies of the dynamo
waves identified in Fig.~\ref{fig:radial_periodogram}, as expected
from the quadratic dependence of $\mathbf{S}_{\rm w}$
on the magnetic field within our mean-field
model. {At $|z/r|=0.20$, we examined three peaks
at $f=(1.68,\,2.00,\,2.60)\times10^{-3}\,c/r_g$.
Accounting for the relative Fourier phases at different
radii, we find that the dominant contributions to these
peaks originate within the radial wave zones predicted
in Section~\ref{sec:wave_theory} for dynamo waves
oscillating at $f/2$.}
Thus, despite partial cancellation of fluctuations across
radii and hemispheres, spatial integration neither washes
out the variability of the Poynting flux nor entirely
erases the spectral signatures of individual dynamo waves.

\subsection{Dynamical response of the disk atmosphere}
\label{sec:dynamics}
\begin{figure*}
    \includegraphics[width=0.99\textwidth]
    {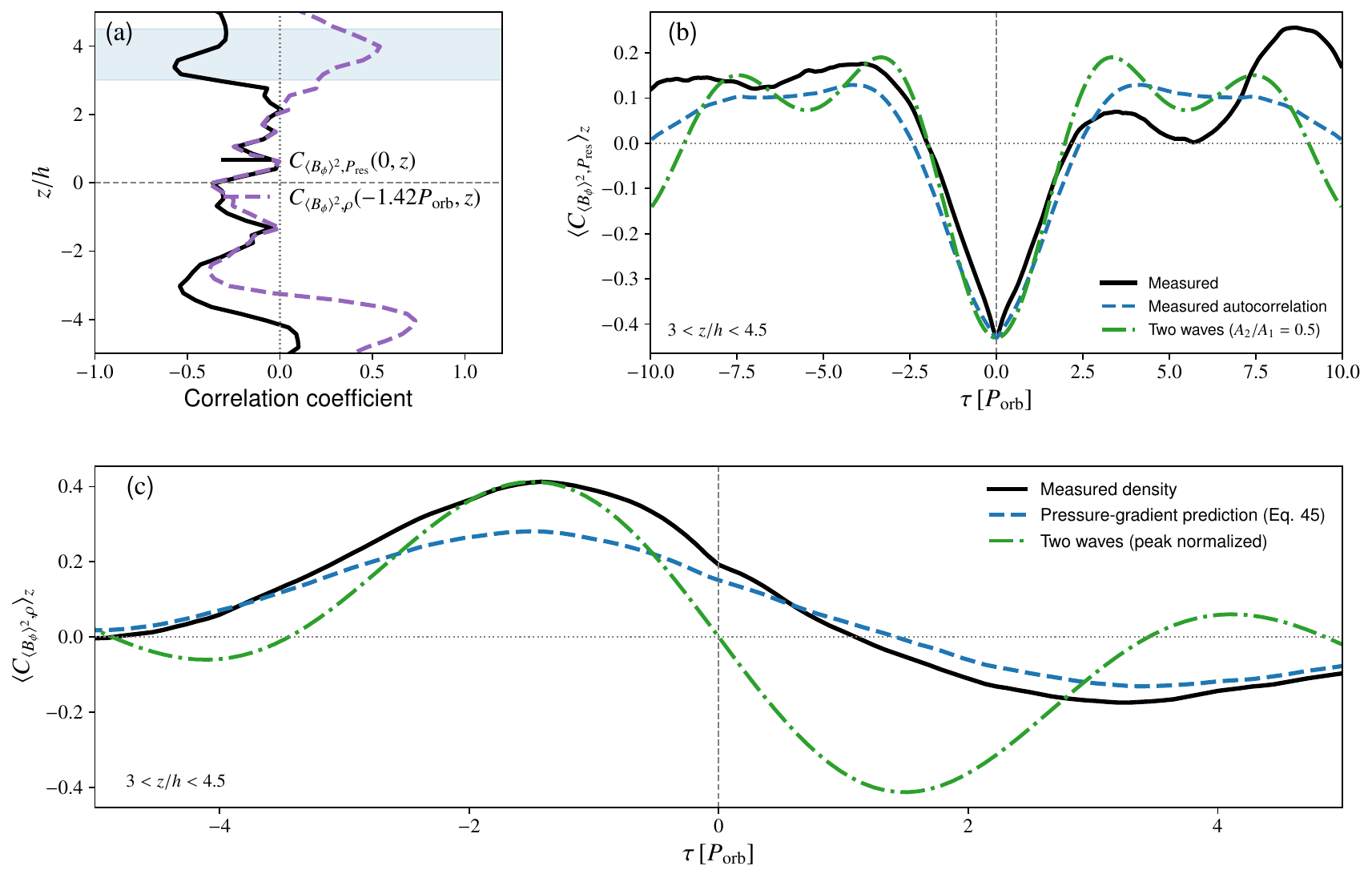}
    \caption{
    Temporal correlations between the squared mean
    toroidal magnetic field, $\mean{B_\varphi}^2$,
    and the thermodynamic properties of the disk
    atmosphere at $r=20r_g$ in the $h/r=0.1$
    simulation.
    (a) Zero-lag correlation with the residual pressure, $P_{\rm res}$ (black),
    and correlation with the density at
    $\tau=-1.42P_{\rm orb}$ (purple dashed),
    as functions of height.
    The shaded region indicates $3<z/h<4.5$.
    (b) Cross-correlation with $P_{\rm res}$,
    averaged over the shaded region (black),
    compared with the prediction obtained from
    the measured magnetic-pressure autocorrelation
    (blue dashed) and the analytical two-wave
    model (green dash-dotted).
    Both predictions are normalized to the
    measured zero-lag correlation.
    (c) Cross-correlation with the density over
    the same region (black), compared with the
    prediction from the measured vertical
    total-pressure gradients (blue dashed)
    and the analytical two-wave model
    (green dash-dotted).
    The two-wave density model is normalized
    to the measured positive correlation maximum.
    The analytical models adopt the theoretical
    frequencies from Section~\ref{sec:wave_theory}
    and an illustrative amplitude ratio
    $A_2/A_1=0.5$.
    The pressure-gradient prediction reproduces
    the main temporal features of the density
    response, while the two-wave model captures
    the approximate lag of its positive maximum.
    }
    \label{fig:pressure_correlation}
\end{figure*}

The dynamo waves described in the preceding sections
are propagating magnetic patterns, whose behavior can
be reproduced by a kinematic mean-field model.
However, similar cyclic magnetic structures have
also been associated with magnetic buoyancy in
previous studies
\citep{brandenburg_dynamo-generated_1995,miller_formation_2000,blaes_dissipation_2011}.
This raises the question of whether the dynamo waves
are accompanied by a dynamical response of the disk
atmosphere, and in particular whether they influence
its thermodynamic properties.

To investigate this behavior, we first consider the
residual pressure,
\begin{equation}
    P_{\rm res} = \mean{P_{\rm thermal}}
    + \frac{\mean{\delta B^2}}{2},
\end{equation}
which includes the thermal pressure and the magnetic
pressure associated with non-axisymmetric fluctuations,
but excludes the magnetic pressure of the mean field.

Figure~\ref{fig:current}(c) shows the relative
fluctuations of $P_{\rm res}$ after removing the
slowly evolving background using a Gaussian temporal
average over $5P_{\rm orb}$, denoted by the
superscript ${\rm bg}$.
Strong fluctuations are present in the disk
atmosphere, particularly at $|z/h|\gtrsim3$,
and exhibit structures associated with the
vertically propagating dynamo waves.

While the time-averaged thermal pressure dominates
the turbulent magnetic pressure at $|z/h|\simeq 3$,
the two become comparable at $|z/h|\simeq 4$.
In both regions, however, the rms fluctuations of
the turbulent magnetic pressure exceed those of the
thermal pressure, such that the temporal variability
of $P_{\rm res}$ is predominantly magnetic.

The dynamo waves introduce fluctuations on an
intermediate timescale, with characteristic periods
of order $10P_{\rm orb}$, shorter than the secular
evolution of the accretion flow but considerably
longer than both the characteristic timescale of
the underlying MRI turbulence and the vertical
pressure adjustment timescale,
$h/c_s\sim\Omega_K^{-1}$.
We therefore expect the atmosphere to remain
approximately in vertical force balance as the mean
magnetic pressure varies.
To leading order, we neglect variations in the
atmospheric weight, deferring the analysis of their
role in the vertical force balance to the following
subsection.
Assuming that the pressure at large heights remains
approximately constant, variations in the mean
magnetic pressure should then be compensated by
variations in the residual pressure,
\begin{equation}
    \delta^t P_{\rm res}
    \simeq
    -\frac{1}{2}\delta^t\mean{B_\varphi}^2,
\end{equation}
where $\delta^t$ denotes fluctuations relative to
the temporal mean, and we are interested in those
occurring on the intermediate timescale associated
with the dynamo waves.
We thus expect an anticorrelation between the mean
magnetic pressure and the residual pressure, which
we now test.

To test this prediction, we compute the temporal
Pearson cross-correlation between
$\mean{B_\varphi}^2$ and $P_{\rm res}$,
\begin{equation}
C_{X,Y}(\tau,z)=
\frac{\mathrm{Cov}_{t,\tau}
[X(t),Y(t+\tau)]}
{\sigma_X(\tau,z)\sigma_Y(\tau,z)},
\end{equation}
where the covariance and standard deviations
are evaluated over the overlapping time intervals
at each lag.
Unlike the spacetime diagrams, these correlations
are computed without removing the slowly evolving
background.
Positive $\tau$ indicates that fluctuations
in $Y$ follow those in $X$.

Figure~\ref{fig:pressure_correlation}(a) shows
the zero-lag correlation between
$\mean{B_\varphi}^2$ and $P_{\rm res}$ as a function
of height.
A pronounced anticorrelation is present in the
disk atmosphere, reaching approximately $-0.5$
around $|z/h|\sim3$--4.
Thus, increases in the mean magnetic pressure
tend to be accompanied by decreases in the
combined turbulent magnetic and thermal pressures,
consistent with the approximate pressure
compensation predicted above.

If $P_{\rm res}$ adjusts sufficiently rapidly
to variations in the mean magnetic pressure,
the temporal dependence of their cross-correlation
should follow the magnetic-pressure
autocorrelation.
Normalizing this prediction to the measured
zero-lag correlation gives
\begin{equation}
\begin{split}
C_{\mean{B_\varphi}^2,P_{\rm res}}(\tau,z)
\simeq&
\,C_{\mean{B_\varphi}^2,P_{\rm res}}(0,z)\\
&\times
C_{\mean{B_\varphi}^2,\mean{B_\varphi}^2}(\tau,z).
\end{split}
\label{eq:pressure_corr_model}
\end{equation}
Figure~\ref{fig:pressure_correlation}(b) compares
this prediction with the measured cross-correlation,
averaged over $3<z/h<4.5$.
The model reproduces the approximate positions
and amplitudes of the main correlation features,
suggesting that pressure equilibration captures
an important part of the atmospheric response.

We can also relate this temporal structure to
the dynamo-wave theory developed in
Section~\ref{sec:wave_theory}.
As a simple approximation, we consider the
superposition of two waves with frequencies
$\omega_1=\omega_{\min}=0.058\Omega_K$ and
$\omega_2=\omega_{\rm peak}=0.13\Omega_K$.
Because the magnetic pressure depends quadratically
on the field, these waves generate fluctuations
at twice their individual frequencies and at
their sum and difference frequencies.
Their autocorrelation is derived in
Appendix~\ref{app:two_wave}.

For the illustrative amplitude ratio
$A_2/A_1=0.5$, the resulting prediction is
shown in Fig.~\ref{fig:pressure_correlation}(b).
Despite its simplicity, the two-wave model
captures the main temporal structure of the
measured correlation, particularly the central
anticorrelation and the approximate positions
of the positive lobes.
The agreement is less precise away from the
central peak, as expected for a model that
neglects the broader spectrum of fluctuations.

Together, these results suggest that the dynamo
waves are accompanied by a rapid adjustment of
the atmospheric pressure, predominantly through
variations in the turbulent magnetic field.
One possible explanation is that variations in
the mean magnetic field modify the underlying
MRI turbulence, and consequently its turbulent
magnetic pressure, although this mechanism
remains to be investigated.

\subsection{Density and other thermodynamic correlations}
\label{sec:thermodynamic_response}

We now examine whether the pressure variations
identified above are accompanied by changes in
the atmospheric density and temperature.
Figures~\ref{fig:current}(d,e) show the relative
density and isothermal sound-speed fluctuations,
with $c_s=\sqrt{\mean{P}/\mean{\rho}}$.
As for the pressure fluctuations, the slowly
evolving background is removed using a Gaussian
temporal average over $5P_{\rm orb}$.
Both quantities exhibit significant variability
at $|z/h|\gtrsim3$.
The density shows relatively well-defined structures
associated with the propagating dynamo waves, whereas
the sound-speed fluctuations are less organized and
have amplitudes of only $\sim2\%$. The response is thus nearly isothermal due to
our rapid cooling prescription \citep{noble_direct_2009}.

The density variations are particularly interesting
in the context of magnetic buoyancy.
If the dynamo waves corresponded to buoyantly rising
magnetic structures, one might expect regions of
enhanced mean magnetic pressure to be associated
with a local density deficit.
However, the measured density does not exhibit
such a simple anticorrelation with
$\mean{B_\varphi}^2$.
Instead, Fig.~\ref{fig:pressure_correlation}(a)
shows a positive correlation at a negative lag
of $\tau\simeq-1.42P_{\rm orb}$, strongest in
the disk atmosphere.
The corresponding temporal cross-correlation,
shown in Fig.~\ref{fig:pressure_correlation}(c),
reaches approximately $0.4$ near this lag when vertically averaged and $0.6$ when not averaged vertically.

We now relax the assumption of constant atmospheric
weight adopted in the previous subsection.
Neglecting vertical inertia, magnetic tension, and
other non-pressure stresses, the temporal fluctuations
in the vertical momentum equation satisfy
\begin{equation}
    \frac{\partial}{\partial z}\delta^t P_{\rm tot}
    \simeq -z\Omega_K^2\delta^t\mean{\rho},
\end{equation}
where $P_{\rm tot}=P_{\rm res}+\mean{B_\varphi}^2/2$.
Thus, departures from pressure compensation are
associated with density fluctuations.

The density fluctuations predicted from the measured
vertical total-pressure gradients are strongly
correlated with those measured in the simulation,
with a zero-lag correlation of $\sim 0.9$ and
comparable fractional rms fluctuations of
$\sim 0.16$ and $\sim 0.19$, respectively.
The predicted density fluctuations also reproduce
the main temporal features of the measured
cross-correlation with $\mean{B_\varphi}^2$, including
its positive maximum at negative lag
(blue dashed curve in Fig.~\ref{fig:pressure_correlation}c).
As illustrated by the two-wave model in Appendix~\ref{app:two_wave},
a phase shift naturally arises from taking the
vertical derivative of a propagating pressure
perturbation. For illustration, assuming that the residual
total-pressure fluctuations retain the phase of
the mean magnetic-pressure fluctuations, this
simple model predicts a positive correlation
maximum at $\tau\simeq-1.5P_{\rm orb}$,
close to the measured value.

Overall, the atmospheric response is more naturally
understood in terms of pressure equilibration in
response to vertically propagating dynamo waves
than as a sequence of buoyantly rising, underdense
magnetic structures.
Although this does not exclude a contribution from
magnetic buoyancy, the density structures need
not themselves move at the wave phase speed.

Finally, the sound speed is anticorrelated with
$\mean{B_\varphi}^2$ at nearly zero lag, with an
average correlation of approximately $-0.45$.
However, the rapid cooling imposed by our
simplified prescription limits the physical
interpretation of these thermal fluctuations
\citep{noble_direct_2009}.

\section{Discussion and conclusion}
\label{sec:discs_conclu}
\subsection{Summary}
In this work, we investigated the spatial and temporal
coherence of the MRI dynamo using the suite of
high-resolution global GRMHD simulations introduced in
our companion paper \citep{jacquemin-ide_thinner_2026},
spanning three disk thicknesses ($h/r=0.1$, $0.2$,
and $\sim0.3$).
While all three simulations exhibit quasi-periodic
reversals of the mean toroidal magnetic field, the
coherence of these reversals decreases considerably
with increasing disk thickness.
In particular, in our thinnest disk, we find that the
magnetic structures traditionally associated with
butterfly diagrams are part of a more complex wave
pattern, propagating both vertically away from the disk
midplane and radially outward.
These waves organize into distinct radial zones, with
characteristic wavelengths and periods increasing with
distance from the BH.

To understand the origin of these waves, we examined
the applicability of a simple mean-field closure for
the turbulent EMF, involving a dynamo coefficient
$\alpha_D$ and a turbulent resistivity $\eta$.
Interestingly, only in our thinnest disk are the
correlations sufficiently strong to justify this
closure and reliably estimate the mean-field
coefficients.
We find that $\alpha_D$ changes sign across the disk
midplane, while both $\alpha_D/c_s$ and $\eta/(c_sh)$
exhibit a relatively weak radial dependence, motivating
the adoption of a self-similar mean-field model.

Within this framework, we developed a kinematic theory
describing the propagation of dynamo waves in the
poloidal plane of a global accretion disk.
The theory predicts that waves of a given frequency
are confined to a finite radial extent, within which
their growth rate and propagation speed vary.
Despite its simplicity, the model shows excellent
agreement with several independent properties of the
dynamo waves measured in our thinnest disk.
In particular, it reproduces their characteristic
frequencies and radial extent, their radial and
vertical wavefront trajectories, and their magnetic
polarization.
Remarkably, the predicted amplitude ratio and phase
difference of $3\pi/4$ between the radial and
toroidal magnetic fields are recovered over a broad
radial extent of the accretion flow.
The polarization of the vertical magnetic field is
also broadly consistent with the theory, except in
the innermost regions where its phase relationship
with the toroidal field becomes less well defined.

Finally, we investigated the magnetic and dynamical
consequences of these waves for the disk atmosphere.
We find that the dynamo waves are associated with
the vertical transport of magnetic energy away from
the disk midplane and organize regions of enhanced
current density, potentially modulating the energy
supplied to the corona and the sites of magnetic
dissipation.
The Poynting flux associated with the turbulent EMF
retains a fractional rms of $\sim32$--$35\%$ even
after integration over both hemispheres and a broad
radial extent of the disk, while its power spectrum
retains signatures of individual dynamo waves.
Furthermore, the waves are accompanied by coherent
fluctuations in the pressure and density of the disk
atmosphere.

We show that these fluctuations can be understood
in terms of vertical force balance: variations in
the mean magnetic pressure are partially compensated
by variations in the turbulent magnetic and thermal
pressures, while the remaining total-pressure
gradients account for the density fluctuations.
This interpretation does not require the vertical
propagation of the magnetic structures to be driven
by magnetic buoyancy.

\subsection{Applicability and implications of the mean-field dynamo model}

As shown in Sections~\ref{sec:wave_prop} and
\ref{sec:meanfield_coeff}, the coherence of the dynamo waves
decreases with increasing disk thickness, as do the correlations
required to construct our mean-field closure. Interestingly,
the theory developed in Section~\ref{sec:wave_theory} may itself
provide insight into the origin of this behavior.
In particular, one of the consistency conditions of our
model is that the characteristic dynamo length be smaller
than the disk scale height, i.e.
\begin{equation}
    \frac{\ell_D}{h}
    =\frac{\eta}{|\alpha_D|h}\lesssim1.
\end{equation}

In our companion paper \citep{jacquemin-ide_thinner_2026},
we showed that the strength of the self-consistently
generated vertical magnetic field increases with $h/r$,
leading to stronger MRI turbulence. In particular, we found
that the turbulent stress approximately follows
$\alpha_\nu\simeq5\beta_z^{-1/2}$
\citep[see also][]{salvesen_accretion_2016,begelman_saturation_2023},
with $\alpha_\nu\propto(h/r)^{2.5}$, implying
$\beta_z^{-1}\propto(h/r)^5$ in our simulations.
Assuming a constant turbulent magnetic Prandtl number,
these scalings can be used to estimate the turbulent
resistivity in our thicker disks. Comparing the turbulent
resistivity measured in Section~\ref{sec:meanfield_coeff}
with the turbulent stress measured in our companion paper
for the $h/r=0.1$ simulation, we estimate
$\mathrm{Pm}_t\simeq5$, a value we adopt for all three
disk thicknesses \citep{begelman_saturation_2023}. We further assume that $\alpha_D/c_s$
depends only weakly on the vertical magnetization
\citep[see][]{gressel_characterizing_2015}.

Using the turbulent stress measured in our companion paper
and adopting $\mathrm{Pm}_t=5$, we estimate the turbulent
resistivity as $\eta\simeq2\alpha_\nu c_s h/(3\mathrm{Pm}_t)$.
Assuming $|\alpha_D|/c_s\simeq(3-5)\times10^{-3}$
for all three disk thicknesses, we obtain
$\ell_D/h\sim0.2$--$0.4$, $0.8$--$1.3$, and $3.5$--$5.8$
for $h/r=0.1$, $0.2$, and $0.3$, respectively.
Although these estimates remain uncertain, given that the
mean-field coefficients cannot be reliably measured in the
two thicker disks, they suggest that the consistency
condition becomes marginal in the intermediate-thickness
disk and is strongly violated in the thickest disk.

More generally, we can derive a criterion for the
applicability of our mean-field dynamo model as a function
of the vertical magnetization,
\begin{equation}
    \frac{\ell_D}{h}
    \simeq\frac{2\alpha_\nu}{3\mathrm{Pm}_t}
    \frac{c_s}{|\alpha_D|}
    \simeq(130\text{--}220)\beta_z^{-1/2}.
\end{equation}
Thus, the consistency condition $\ell_D/h\lesssim1$
becomes marginal at $\beta_z\sim10^4$--$10^5$.
This is qualitatively consistent with the stratified
shearing-box simulations of \cite{salvesen_accretion_2016},
who found that increasing the net vertical magnetization
progressively disrupts the dynamo cycles, although our
model predicts a loss of coherence at weaker magnetizations. The quantitative discrepancy may partly arise from the
larger values of $|\alpha_D|/c_s$ measured in stratified
shearing-box simulations \citep{gressel_characterizing_2015},
although this alone is unlikely to account for the difference.

A second limitation of our wave theory arises from the
radial scale separation, $h<K_R^{-1}<R$, which in
dimensionless form becomes
\begin{equation}
    \frac{h}{R}\frac{\ell_D}{h}
    < k_R < \frac{\ell_D}{h}.
\end{equation}
Increasing disk thickness both narrows the range of
permitted radial scales and rapidly increases the lower
bound, $\ell_D/R\propto(h/r)^{3.5}$, further compromising
its applicability.

Interestingly, \cite{salvesen_accretion_2016} also found
that increasing the net vertical magnetization leads to
longer dynamo cycles before their eventual disappearance.
This is consistent with the period of the fastest-growing
dynamo mode predicted by our theory,
\begin{equation}
    P_{\rm dyn}\propto
    \frac{\eta^{1/3}}{|\alpha_D|^{2/3}}
    \propto\beta_z^{-1/6},
\end{equation}
under the assumptions adopted above.
Conversely, the much shorter cycles observed in our
thickest disk provide further evidence of the breakdown
of our wave model.

We emphasize, however, that the absence of coherent dynamo
waves does not imply the absence of dynamo action.
This distinction is also apparent in simulations of dwarf
nova accretion disks, where convection can suppress
toroidal-field reversals despite sustained MRI turbulence
\citep{coleman_convective_2017}.
Indeed, magnetic-field generation is more efficient in our
thicker disks, despite their less coherent butterfly
diagrams \citep{jacquemin-ide_thinner_2026}.
The mean-field model adopted here may simply provide an
effective description of the nonlinear feedback of
non-axisymmetric MRI modes onto the axisymmetric magnetic
field \citep{lesur_self-sustained_2008} under particular
conditions.
In thicker disks, the increasing characteristic
dynamo scales relative to both the disk scale height
and radius suggest that a more global description
of the MRI dynamo may be required. This limitation
is distinct from those inherent to the kinematic
approximation discussed in Section~\ref{sec:theory_lims_satur}.


\subsection{Implications for coronal energetics and variability}
Our results suggest that MRI dynamo waves may play an
important role in both powering the corona and regulating
its variability. The waves transport magnetic energy into the disk atmosphere,
providing a complementary mean-field interpretation of the
magnetic-field generation and transport responsible for the
magnetically elevated structures identified in our companion
paper \citep{jacquemin-ide_thinner_2026}.
Furthermore, the enhanced current densities associated with
reversals of the mean toroidal magnetic field suggest that
the dynamo waves may organize the sites of magnetic
reconnection, thereby modulating coronal heating and
particle acceleration.

The potential contribution of MRI dynamo cycles to the
variability of accreting BHs has previously been investigated
in global MHD simulations
\citep{oneill_low-frequency_2011,hogg_testing_2016,hogg_influence_2018}.
In particular, \cite{hogg_testing_2016} showed that the
MRI dynamo introduces low-frequency fluctuations in the
Maxwell stress, which subsequently drive fluctuations in
the mass accretion rate. Our results suggest a complementary
mechanism through which the MRI dynamo may influence the
observed emission, by directly modulating the magnetic
energy supplied to the corona. An important question concerning the observational
relevance of this mechanism is whether the associated
fluctuations survive integration over a substantial
radial extent of the disk \citep{oneill_low-frequency_2011}.
Interestingly, we find that the Poynting flux associated
with the turbulent EMF retains a fractional rms of
$\sim32$--$35\%$ when integrated over both hemispheres
and the radial extent $5<r/r_g<40$.
Although this is partly due to the radial concentration
of the magnetic power supplied to the atmosphere,
the power spectrum of the spatially integrated flux
also retains signatures of individual dynamo waves.
Thus, neither the amplitude of the variability
associated with the MRI dynamo nor its characteristic
spectral features are entirely washed out by spatial
integration.

For a $10\,M_\odot$ BH, the characteristic dynamo
frequencies at $R\sim10$--$40\,r_g$ are of order
$1$--$10$ Hz, well within the range of frequencies
characterizing the X-ray variability of XRBs \citep{ingram_review_2019}.
Interestingly, as illustrated by our model for
the atmospheric pressure fluctuations, the coexistence
of dynamo waves with different frequencies introduces
additional variability at their harmonics and beat
frequencies.
Together with the broad range of frequencies and
radial extents of the dynamo waves, this suggests
that the MRI dynamo may naturally contribute to
broadband coronal variability.
However, the survival of narrow spectral features
associated with individual dynamo waves in the
spatially integrated Poynting flux also lends support
to previous suggestions that MRI dynamo cycles may
give rise to low-frequency QPOs
\citep{oneill_low-frequency_2011,
begelman_accretion_2015,
salvesen_accretion_2016}.

Finally, the dynamical response of the disk atmosphere
to the magnetic-pressure variations associated with the
dynamo waves suggests that they may also modulate the
radiative properties of the corona. Interestingly,
radiation-MHD simulations have already identified a
connection between MRI dynamo action and the vertical
transport of radiation \citep{blaes_dissipation_2011}.
Determining how the dynamo waves affect the thermodynamic
properties of the corona and how their associated
fluctuations translate into variability of the emerging
radiation will require simulations incorporating more
realistic plasma thermodynamics and radiative processes.

\section*{Acknowledgements}

JJ and MCB acknowledge support from NASA grants 80NSSC22K0826, 80NSSC24K0941, and 80NSSC24K1174. J.J. acknowledges support by NSF grants AST-2307983.
This research used resources of the National Energy Research
Scientific Computing Center, a DOE Office of Science User Facility
supported by the Office of Science of the U.S. Department of Energy
under Contract No. DE-AC02-05CH11231 using NERSC award
HEP-ERCAP0037682 and NP-ERCAP0029085.  This research used resources of the Oak Ridge Leadership Computing Facility, which is a DOE Office of Science User Facility supported under Contract DE-AC05-00OR22725 via Director Discretionary allocations PHY129.

\section*{Data Availability}

The simulation data and analysis products underlying
this article will be made available upon reasonable
request to the corresponding author.



\bibliographystyle{mnras}
\bibliography{example} 




\appendix

\section{Autocorrelation of two dynamo waves}
\label{app:two_wave}

To obtain a simple prediction for the temporal correlations
of the magnetic pressure, we consider the superposition of
two dynamo waves,
\begin{equation}
    \mean{B_\varphi}(t)
    = A_1\cos(\omega_1 t)
    + A_2\cos(\omega_2 t),
\end{equation}
where $\omega_1$ and $\omega_2$ are their respective
frequencies. The temporal fluctuations of the squared
toroidal field are then
\begin{align}
    X(t) &\equiv
    \mean{B_\varphi}^2
    - \mean{{\mean{B_\varphi}^2}}_t
    \nonumber\\
    &= \frac{A_1^2}{2}\cos(2\omega_1 t)
    + \frac{A_2^2}{2}\cos(2\omega_2 t)
    \nonumber\\
    &\quad + A_1A_2\cos[(\omega_1-\omega_2)t]
    \nonumber\\
    &\quad + A_1A_2\cos[(\omega_1+\omega_2)t].
\end{align}

Assuming a sufficiently long averaging interval and
distinct frequencies, the normalized autocorrelation
$C_{X,X}(\tau)=\overline{X(t)X(t+\tau)}/\overline{X^2}$
becomes
\begin{equation}
\boxed{
C_{X,X}(\tau)=
\frac{
\begin{aligned}
&\cos(2\omega_1\tau)
+q^4\cos(2\omega_2\tau)\\
&+4q^2\cos[(\omega_1-\omega_2)\tau]\\
&+4q^2\cos[(\omega_1+\omega_2)\tau]
\end{aligned}
}{
1+q^4+8q^2
},
}
\label{eq:two_wave_corr}
\end{equation}
where $q=A_2/A_1$.

If the residual pressure,
$P_{\rm res}=P_{\rm thermal}+P_{\rm turb}$,
responds approximately instantaneously and in antiphase
to the mean magnetic-pressure fluctuations, its
cross-correlation with $\mean{B_\varphi}^2$ satisfies
\begin{equation}
C_{\mean{B_\varphi}^2,P_{\rm res}}(\tau)
\simeq
C_{\mean{B_\varphi}^2,P_{\rm res}}(0)
C_{X,X}(\tau).
\label{eq:two_wave_pressure}
\end{equation}
This approximation assumes that pressure fluctuations
unrelated to the dynamo waves are uncorrelated with $X$.

In Fig.~\ref{fig:pressure_correlation}, we evaluate
Eq.~\eqref{eq:two_wave_pressure} using the theoretical
frequencies $\omega_1=\omega_{\min}=0.058\Omega_K$
and $\omega_2=\omega_{\rm peak}=0.13\Omega_K$,
with an illustrative amplitude ratio $q=0.5$.
The overall amplitude is fixed by the measured
zero-lag cross-correlation.

We can extend this model to the density fluctuations
by including the vertical propagation of the dynamo
waves. We consider
\begin{equation}
    \mean{B_\varphi}(z,t)
    = A_1\cos(k_1z-\omega_1t)
    + A_2\cos(k_2z-\omega_2t),
\end{equation}
where $k_1$ and $k_2$ are the vertical wavenumbers.
The dynamo-wave dispersion relation gives
\begin{equation}
    k_i = \frac{2\omega_i^2}{|\alpha_D|S}.
\end{equation}

As discussed in Section~\ref{sec:consequences}, approximate
vertical pressure balance relates the density fluctuations
to the vertical gradient of the total pressure,
\begin{equation}
    \delta^t\mean{\rho}
    \simeq
    -\frac{1}{\Omega_K^2z}
    \frac{\partial\delta^t P_{\rm tot}}{\partial z},
\end{equation}
where
$P_{\rm tot}=P_{\rm res}+\mean{B_\varphi}^2/2$.
For a simple analytical estimate, we assume that
the total-pressure fluctuations associated with
the dynamo waves have the same temporal and vertical
dependence as $\delta^t\mean{B_\varphi}^2$.
Neglecting variations in the wave amplitudes with
height, we therefore obtain, at fixed $z>0$,
\begin{equation}
    \delta^t\mean{\rho}
    \propto
    -\frac{\partial}{\partial z}
    \delta^t\mean{B_\varphi}^2.
\end{equation}
The vertical derivative introduces a quarter-period
phase shift between each magnetic-pressure harmonic
and the corresponding density fluctuation.

Squaring the two-wave magnetic field produces four
harmonics, with temporal frequencies
\begin{equation}
    \nu_j =
    \left(
    2\omega_1,\,
    2\omega_2,\,
    \omega_2-\omega_1,\,
    \omega_1+\omega_2
    \right),
\end{equation}
and corresponding vertical wavenumbers
\begin{equation}
    K_j =
    \left(
    2K_1,\,
    2K_2,\,
    K_2-K_1,\,
    K_1+K_2
    \right).
\end{equation}
For $\omega_2>\omega_1$ and $K_2>K_1$,
the normalized cross-correlation between the
squared mean toroidal field and the density
fluctuations becomes
\begin{equation}
\boxed{
C_{\mean{B_\varphi}^2,\rho}(\tau)
=
-\frac{
    \displaystyle\sum_{j=1}^{4}
    W_j K_j\sin(\nu_j\tau)
}{
    \displaystyle
    \sqrt{
        \left(\sum_{j=1}^{4}W_j\right)
        \left(\sum_{j=1}^{4}W_jK_j^2\right)
    }
},
}
\label{eq:two_wave_density}
\end{equation}
where
\begin{equation}
    W_j=(1,q^4,4q^2,4q^2).
\end{equation}
As in the magnetic-pressure autocorrelation,
we assume a sufficiently long averaging interval
for cross terms between distinct frequencies
to vanish. The same expression applies below
the midplane for waves propagating away from the
disk, since both $z$ and the vertical wavenumbers
change sign.

The vertical derivative weights each harmonic
by its wavenumber and introduces a sine dependence,
allowing a positive density correlation at negative
lag. For the illustrative amplitude ratio $q=0.5$
adopted above, the largest contribution arises
from the sum-frequency component,
$\omega_1+\omega_2=0.188\Omega_K$.
Its quarter-period phase shift corresponds to
\begin{equation}
    \tau \simeq
    -\frac{\pi}{2(\omega_1+\omega_2)}
    \simeq -1.33P_{\rm orb}.
\end{equation}
Including all four harmonics in
Eq.~\eqref{eq:two_wave_density} gives a positive
correlation maximum at
$\tau\simeq-1.5P_{\rm orb}$, close to the value
measured in the simulations.

This simple model illustrates how the vertical
propagation of dynamo waves can account for the
observed phase relationship between density and
mean magnetic pressure. While the full density
response is reproduced using the measured
total-pressure gradients in
Section~\ref{sec:consequences}, the analytical model
captures only the contribution associated with
the assumed two-wave structure.





\bsp	
\label{lastpage}
\end{document}